\documentclass[11pt]{article}
\usepackage[a4paper,margin=1in]{geometry}
\usepackage{amsmath,amssymb,amsfonts,mathtools,booktabs}
\usepackage{bm}
\usepackage{cite}
\usepackage{hyperref}
\usepackage{eurosym}
\usepackage{tabularx,epsfig,color,tabularx,epstopdf}
\usepackage{graphicx}
\usepackage{dcolumn}
\usepackage{indentfirst}
\newcommand{\ii}{\mathrm{i}}
\newcommand{\dd}{\mathrm{d}}
\newcommand{\R}{\mathbb{R}}
\newcommand{\C}{\mathbb{C}}
\newcommand{\SigmaSpec}{\Sigma}

\title{Numerical computation of the scattering data for the
	Zakharov--Shabat problem with general step-like data}
	\author{Lei Liu$^{1}$\thanks{Corresponding
		author, with e-mail address as
		liueli@126.com}, Lei Wang$^{2}$\\		
	{\em 1. College of Mathematics and Statistics, and}\\
	{\em Key Laboratory of Nonlinear Analysis and its Applications, Ministry of Education,}\\
	{\em Chongqing University, Chongqing 401331, China}\\
	{\em 2. School of Mathematics and Physics, North China Electric Power University,}\\
	{\em	Beijing 102206, People’s Republic of China}}
\date{}

\begin{document}
	
	\maketitle

\begin{abstract}
	We develop numerical methods for computing the scattering data of the
	direct scattering transform of the nonlinear Schr\"odinger equation with step-like oscillatory backgrounds. After removing the background phase and far-field exponential factors, we  consider a fourth-order commutator-free Magnus (CFM4) method and a Chebyshev spectral collocation method. In addition to the computation of 
	the reflection coefficient or scattering matrix, we also develop an accurate discrete-spectrum search based on a Wronskian approach for non-embedded discrete eigenvalues and spectral singularities. The argument principle is applied locally to confirm the detected zeros and their multiplicities.
	Derivatives of the scattering matrix are computed by differentiating the numerical propagation, yielding the associated norming coefficients. Finally, we present numerical experiments for four potentials with known exact scattering data: one dark soliton, a box-shaped potential, one breather, and a step-like
	potential with a spectral singularity. The results demonstrate fourth-order
	convergence for CFM4 and spectral convergence for Chebyshev collocation on smooth propagation intervals.
	These methods provide a useful foundation for the further development of numerical inverse scattering transform methods for more general step-like initial data.
\end{abstract}
	
	\section{Introduction}
	Since the 1970s, there have been many important advances in nonlinear mathematical physics, driven by the discovery of the complete integrability of certain nonlinear partial differential equations, e.g., Korteweg–de Vries (KdV) and nonlinear Schr\"odinger (NLS) equations~\cite{ZakharovShabat1972,AblowitzSegur1981}. The inverse scattering transform (IST) for the nonlinear integrable equations, particularly with non-decaying potentials, has been extensively studied in recent years~\cite{Prinari2023}. One-dimensional nonlinear integrable evolution models admit Lax pairs, which consist of two linear operators~\cite{AblowitzSegur1981}. With the help of the Lax pairs, the IST provides a systematic method to analytically solve nonlinear evolution equations, which is similar to the Fourier transform solving linear initial-value problems~\cite{AblowitzSegur1981,Turitsyn2017}.
	The IST proceeds in three conceptual steps. First, the direct scattering problem maps the initial nonlinear potential  into a set of scattering data or
	the IST spectrum—including continuous reflection coefficients (or radiation spectra), discrete eigenvalues (soliton spectra) and the norming coefficients associated with the discrete eigenvalues~\cite{Turitsyn2017,Frumin2017}. Second, the temporal evolution of the nonlinear equation translates into a simple linear evolution for each scattering datum. Third, the inverse scattering problem reconstructs the potential function at any later time from the evolved spectral data, typically by solving a Riemann-Hilbert problem or a Gelfand-Levitan-Marchenko equation~\cite{Turitsyn2017,NovikovEtAl1984}.
	
	The one-dimensional NLS equation is a well-known integrable model in nonlinear optics, hydromechanics and Bose-Einstein condensates~\cite{ZakharovShabat1972,Turitsyn2017,Frumin2017,Dudley2014}.  The recent developments
	of the IST theory for the NLS equation have stimulated experimental
	studies of complex phenomena such as the nonlinear stage of modulational instability~\cite{Biondini2016},  integrable turbulence~\cite{SotoCrespo2016}, soliton gas~\cite{SuretEtAl2024} and multiple Fermi–Pasta–Ulam–Tsingou 
    recurrences~\cite{PierangeliEtAl2018}. The dimensionless NLS equation has the following form
	  \begin{equation}
		i q_t+ \frac12q_{xx}-\sigma |q|^2 q =0,
		\label{NLSE}
	\end{equation}
	where $q(x,t)$ is the complex envelope amplitude,  $x$ and $t$ are the normalized space and time coordinates, the subscripts denote partial derivatives with respect to $x$ and $t$,
	the parameter $\sigma$ is chosen as	$+1$ for the defocusing (normal dispersion) case, and $-1$ for the focusing (anomalous dispersion) case~\cite{AblowitzSegur1981}.

	The scattering data of a nonlinear wave field $q(x,t)$ for Eq.~\eqref{NLSE} can be recovered by solving the direct scattering transform, or Zakharov-Shabat (ZS) spectral problem, which contains the main information about the wave field~\cite{AblowitzSegur1981}.  We can use the scattering data at $t=0$ to explain its dynamical and statistical behavior for $t>0$,  which has recently been experimentally confirmed to hold significant application potential~\cite{Chekhovskoy2019,Perego2024,Mucci2025}.  
	The ZS problem of the NLS equation~\eqref{NLSE} can be written as~\cite{ZakharovShabat1972,AblowitzSegur1981,Prinari2023} 
	\begin{equation}
		\psi_x =
		X(x,\lambda)\psi, \qquad
		X(x,\lambda)
		=
		\begin{pmatrix}
			-i\lambda & q(x,t)\\
			\sigma q^*(x,t) & i\lambda
		\end{pmatrix},
		\label{eq:akns}
	\end{equation}
	where the asterisk denotes the complex conjugate. When $\sigma=1$,  the associated Zakharov–Shabat operator is self-adjoint, so both the continuous spectrum and the possible discrete spectra lie on the real axis~\cite{AblowitzSegur1981}. When $\sigma=-1$, for the rapidly decaying potential $q(x,t)$ as $|x|\to\infty$, the scattering data has a relatively simple spectral structure, that is,  the continuous spectrum lies on the real axis, while the discrete spectra corresponding to the solitonic part are encoded by isolated zeros of the transmission coefficient in complex plane~\cite{AblowitzSegur1981}. 
	For the rapidly decaying potential, researchers have presented some numerical methods
	to compute the scattering data, e.g., the Boffetta–Osborne method~\cite{BoffettaOsborne1992,Burtsev1998}, Ablowitz–Ladik discretization method~\cite{AblowitzLadik1976}, Magnus expansion method~\cite{MullyadzhanovGelash2019} and Chebyshev spectral method~\cite{2013PRSLATrogdon}. 
	Besides, the Fourier or Chebyshev collocation method is an efficient method to find the discrete spectra~\cite{DeconinckKutz2006,CuiWang2024,YousefiKschischang2014}. 
	
	Recently, the IST has been extended to analyze the non-vanishing solutions such as dark solitons, breathers, rogue waves and step-like initial data~\cite{Prinari2023,Biondini2016, Dudley2014,BoutetLenellsShepelsky2021}. The conventional analytical approaches are mainly used to obtain exact solutions and study certain long-time asymptotic behaviors~\cite{AblowitzSegur1981,NovikovEtAl1984,Prinari2023}. For studying the evolution and dynamics with general initial data in the non-decaying case,  the numerical IST method remains an important   area requiring further development~\cite{2013PRSLATrogdon, 2014CPAMOlver, 2012PDTrogdon, 2020NLBilman}. A numerical IST without a discrete spectrum for the defocusing NLS equation with box-type initial data on a nonzero background has been investigated~\cite{Gkogkou2026}. Compared with the decaying or periodic cases, the scattering problem for general step-like initial data is more complicated. Particularly,  the continuous spectrum for the focusing case is no longer restricted to the real axis, and the vertical branch cuts appear in the complex spectral plane~\cite{BoutetLenellsShepelsky2021}. Moreover, the analytic scattering coefficients are naturally defined on a two-sheeted Riemann surface and there may exist spectral singularities (or embedded eigenvalues),
	which occur on the continuous spectrum itself so that the spectral parameter needs to be handled with care.  
	These features make the direct numerical computation of the scattering data much less straightforward than in the zero-boundary case.
	   
	Specifically, for each fixed $t$, we consider potentials $q(x,t)$
	with general step-like oscillatory boundary conditions
	\begin{equation}
		q(x,t)\rightarrow A_\pm e^{i\phi_\pm} e^{-2iB_\pm x},
		\qquad x\to \pm\infty,
		\label{eq:step_boundary}
	\end{equation}
	where $A_\pm\ge 0$ and $B_\pm,\phi_\pm\in\mathbb{R}$, and we require for each side $s\in\{-,+\}$,
	\[
	\int_0^{s\infty} |q(x,t)- A_s e^{i\phi_s} e^{-2iB_s x}|\,dx < \infty
	\quad \text{for all } t\geq 0,
	\]
	This class includes non-vanishing boundary conditions, one-sided zero backgrounds, and asymmetric step-like oscillatory data. 
	For the scattering data at any fixed time $t$, $t$ plays only the role of a parameter in the scattering problem, we suppress it throughout and write $q(x)=q(x,t)$.
	
	From the numerical point of view, it brings significant difficulties and numerical burden due to the appearance of nonzero and highly oscillatory phase background in the far field. 
    Although the associated ZS operator remains linear, imposing the exact asymptotic boundary conditions~\eqref{eq:step_boundary}  leads to a nonlinear eigenvalue problem after truncation. The conventional Fourier or Chebyshev eigenvalue discretizations therefore is no longer valid.
	The step-like potential $q(x,t)$ with oscillatory boundary conditions poses greater challenges for numerical methods, which must avoid inaccurate reflection coefficients and spurious eigenvalues.
	To our knowledge,  there are few studies on comparing efficient and accurate numerical methods for computing the scattering data of the above spectral problem.

	In this paper, we will develop the fourth-order commutator-free Magnus (CFM4) method and the Chebyshev spectral collocation method for computing scattering data from the initial data described above.  Compared with the fourth-order Magnus scheme based on a local Taylor expansion of the potential, the CFM4 scheme requires only evaluations of the potential at quadrature nodes without involving its first and second derivatives, making it particularly attractive for step-like or smooth potential with finite jumps~\cite{Blanes2009}. For smooth initial data, the Chebyshev spectral collocation method can achieve spectral accuracy, making it particularly valuable for accurate computations of potentials possessing a large number of discrete eigenvalues~\cite{Elgindy2009}. Besides,
	to compute the scattering data accurately, we introduce a transformation to reduce as much as possible the ill-conditioning caused by large or oscillatory far-field factors. For the computation of discrete spectra and norming coefficients,  we use the Wronskian to give a stable computation. We present the numerical search methods for both non-embedded spectra and spectral singularities, and verify the detected zeros again using the argument principle.

	The paper is organized as follows. In Section~\ref{sec:analysis}, we first formulate the scattering problem for step-like oscillatory backgrounds and define the Jost solutions and scattering data on the continuous spectrum.
	Section~\ref{sec:method} develops two methods for propagating the phase-normalized Jost solutions, i.e., a CFM4 scheme and a Chebyshev spectral collocation method.
	In Section~\ref{spectrum search}, the search methods for non-embedded discrete spectra and spectral singularities are described respectively. The computation of the corresponding norming coefficients is also presented.
	Finally, in Section~\ref{sec:experiments}, we assess both methods using four examples with known scattering data: dark one-soliton solutions,  box-shaped data, one-breather solutions, and a step-like potential with a spectral singularity.

	\section{IST theory and analytical analysis}
	\label{sec:analysis}
	
	\subsection{Gauge transform and continuous spectrum}
	
	We consider the ZS system \eqref{eq:akns} with the step-like boundary
	condition \eqref{eq:step_boundary}. 
	Due to the presence of oscillatory phase $B_s$, we use the gauge transform
	\begin{equation}
		\tilde{\psi}=e^{iB_s x \sigma_3}\psi,
		\label{gauge}
	\end{equation}
	where the Pauli matrix $\sigma_3=diag(1,-1)$, System \eqref{eq:akns} is
	rewritten as
	\begin{equation}
		\tilde{\psi} _x=\tilde{X}_s (x,\lambda)\tilde{\psi} \qquad
		\tilde{X}_s (x,\lambda)
		=
		\begin{pmatrix}
			-i\mu_s & q(x)e^{2iB_s x}\\
			\sigma q^*(x)e^{-2iB_s x} & i\mu_s
		\end{pmatrix}
		\label{eq:lax}
	\end{equation}
	Here $\mu_s(\lambda)=\lambda-B_s$, and 
	$\tilde{X}_\pm (x,\lambda)$ is independent of $x$ when $x\to \pm\infty$. Then,
	the asymptotic eigenvalues $\gamma_s$ of $\tilde{X}_s (x,\lambda)$ satisfy
	\begin{equation}
		\gamma_s(\lambda)^2
		=
		\sigma A_s^2-\mu_s(\lambda)^2.
		\label{eq:gamma_def}
	\end{equation}
	Requiring $\gamma_s$ to be pure imaginary, i.e., the corresponding asymptotic
	Jost solutions are bounded and oscillatory continuous waves, we obtain
	the continuous spectrum band.
	
	For the focusing case $\sigma=-1$, the full continuous spectrum in the
	physical $\lambda$-plane is
	\begin{equation}
		\SigmaSpec^{\rm f} =
		\R
		\cup \Sigma_-^{\rm f}
		\cup \Sigma_+^{\rm f},
		\label{eq:continuous_spectrum}
	\end{equation}
	where  $\Sigma_s^{\rm f}$ is a spectral band orthogonal to the real axis,
	defined as
	\[
	\Sigma_s^{\rm f}
	=
	\{B_s+i \varsigma:\ -A_s\le \varsigma\le A_s\}.
	\]
	In particular, $\Sigma_s^{\rm f}$ is absent if $A_s=0$.

	For the defocusing case $\sigma=+1$, the full continuous spectrum in the
	physical $\lambda$-plane is
	\begin{equation}
		\SigmaSpec^{\rm df} =
		\Sigma_-^{\rm df}
		\cup \Sigma_+^{\rm df},
		\label{eq:continuous_spectrum2}
	\end{equation}
	where $\Sigma_s^{\rm df}$ are rays on the real axis, defined as
	\[
	\Sigma_s^{\rm df}=(-\infty,B_s-A_s]\cup[B_s+A_s,+\infty).
	\]
	That is to say
	\begin{equation}
		\SigmaSpec^{\rm df}
		=(-\infty,\max\{B_--A_-,B_+-A_+\}]
		\cup[\min\{B_-+A_-,B_++A_+\},\infty).
	\end{equation}
	These two rays may overlap, in which case their union is the whole
	real axis, and there is no vertical component.
	
	In this paper, $\SigmaSpec$ denotes the continuous spectrum regardless of whether the defocusing or focusing case is considered.
	
	\subsection{Boundary conditions and scattering data}

	To determine the scattering data of system \eqref{eq:akns},
	firstly,  we set the Jost matrix of System~\eqref{eq:lax},  $\tilde{\varPsi}_s(x,\lambda)=(\tilde{\psi}_{1s},\tilde{\psi}_{2s})$, for $\lambda \in \C$.
	When $A_s>0$, the asymptotic form of $\tilde{\varPsi}(x,\lambda)$ for $x\to s\infty$
	can be written as
	\begin{equation}
		\tilde{\varPsi}_s(x,\lambda)e^{-\gamma_s(\lambda) x \sigma_3}\to
		\begin{pmatrix}
			1&1\\[1mm]
			\rho_{1s}(\lambda)&
			\rho_{2s}(\lambda)
		\end{pmatrix},
		\label{eq:backgroundbasis}
	\end{equation}
	where
	\begin{equation}
		\rho_{1s}(\lambda)
		=
		e^{-i\phi_s}
		\frac{\gamma_s(\lambda)+i\mu_s(\lambda)}{A_s},\ \
		\rho_{2s}(\lambda)
		=
		e^{-i\phi_s}
		\frac{-\gamma_s(\lambda)+i\mu_s(\lambda)}{A_s}.
		\label{eq:rho_def}
	\end{equation}
     Throughout this paper, when $\lambda\in\mathbb C\setminus\Sigma$, we choose the root
      $\gamma_s(\lambda)$ satisfying
     $\operatorname{Re}\gamma_s(\lambda)>0$.
    For $\lambda$ in the interior of $\Sigma$, the boundary values
     $\gamma_s(\lambda)$ are defined by continuation from
    the specified shore, as described in Section 4.3.

	Therefore, the left and right asymptotic Jost matrices of System \eqref{eq:akns} are 
	\begin{equation}
		\varPsi_s(x,\lambda)=
		e^{-iB_s x \sigma_3}\tilde{\varPsi}_s(x,\lambda).
		\label{eq:jostnormalization}
	\end{equation}
	The scattering matrix is defined by
	\begin{equation}
		\varPsi_-(x,\lambda)=\varPsi_+(x,\lambda)S(\lambda),
		\qquad
		S(\lambda)=
		\begin{pmatrix}
			S_{11}&S_{12}\\S_{21}&S_{22}
		\end{pmatrix}.
		\label{eq:scatteringrelation}
	\end{equation}
	Here, we define the scattering data
	\begin{equation}
		a(\lambda)=S_{11}(\lambda),\qquad
		b(\lambda)=S_{21}(\lambda),
		\label{eq:abdefinition}
	\end{equation}
	and the reflection coefficient
	\begin{equation}
		r(\lambda)=\frac{S_{21}(\lambda)}{S_{11}(\lambda)}.
		\label{eq:reflectiondefinition}
	\end{equation}
	
	If a discrete eigenvalue $\lambda_j\ (j=1,2,..,N_d)$ is a simple zero of $S_{11}$, the discrete connection
	coefficient $b_j$ and the norming coefficient $c_j$ are defined by
	\begin{equation}
		\varPsi_{-,1}(x,\lambda_j)=b_j\varPsi_{+,2}(x,\lambda_j),
		\qquad
		c_j=\frac{b_j}{a'(\lambda_j)},
		\label{eq:normingdefinition}
	\end{equation}
	where the second subscript denotes the column index of the matrix. 
	In addition, if an eigenvalue $\lambda_j$ is non-embedded, i.e., lies outside the continuous spectrum, the two decaying Jost columns of $\tilde{\varPsi}_s(x,\lambda_j)$ are linearly dependent and determine a nonzero eigenfunction in $L^2 (\mathbb{R})$. 
	For a spectral singularity considered here, the corresponding solution is nondecaying in the far field and is not square integrable. 
	
	If $A_+=0$ or $A_-=0$, the ratio in \eqref{eq:rho_def} is singular and the
	corresponding limiting problem is a zero-background ZS system.  In that
	case the asymptotic eigenvector matrix is obtained directly from the decaying component
	of
	\begin{align}
		\tilde{\psi}_x=-i\mu_s(\lambda)\sigma_3\tilde{\psi},
	\end{align}
	depending on $s$ and $\operatorname{Im}\lambda$
	(or $\operatorname{Im}\mu_s$).
	Concretely, for fixed $\lambda$ with $\operatorname{Im}\lambda\geqslant0$, i.e.,
	$\operatorname{Im}\mu_s\geqslant0$, we have
	\begin{align}\label{0intial}
		\tilde{\varPsi}_s(x,\lambda)=
		e^{-i\mu_s x \sigma_3}.
	\end{align}
	It is noted that $\gamma_s\sim-i\mu_s$,
	$\rho_{1s}(\lambda)\sim e^{-i\phi_s}
	\frac{i\sigma A_s}{2\mu_s}$,
	$\rho_{2s}(\lambda)\sim e^{-i\phi_s}\left(
	\frac{2i\mu_s}{A_s} -\frac{i\sigma A_s}{2\mu_s}\right)$,
	when $A_s\rightarrow 0$. Then the asymptotic matrix \eqref{eq:backgroundbasis}
	can reduce to the zero-background asymptotic matrix, that is,
	the asymptotic eigenvector directions in the two cases are compatible.
	Hence Expression~\eqref{eq:backgroundbasis} provides
	a general asymptotic expression valid for nonzero/one-sided-zero step-like, and zero backgrounds on both sides. This fact allows the numerical method to cover mixed zero/nonzero step-like
	backgrounds without essential modification.
	
	\textbf{Remark 2.1}: For simplicity, here
	we discuss only the scattering data defined above
	without separately introducing left and right-incidence reflection coefficients. 
	On possible vertical branch cuts, we only illustrate these
	data on one reference shore; the opposite-shore values are
	recovered from the complete scattering matrix on the reference
	shore via the column-exchange relation~\eqref{eq:embedded_shore_matrix} in Section~4.3.
	When searching for spectral singularities on the continuous spectrum, 
	however, both shore values of the scattering data should be considered.
	
	\section{Numerical method}
	\label{sec:method}
	
	We will consider
	$q(x)$ within a truncated interval $[-L,L]$, where $L>0$ is sufficiently large that the potential is close to its left and right asymptotic states at $x=-L$ and $x=+L$. In other words,   we will assume
	\begin{equation}
		q(x)=
		\begin{cases}
			A_-e^{i\phi_-}e^{-2iB_-x}, & x<-L,\\[4pt]
			A_+e^{i\phi_+}e^{-2iB_+x}, & x>L,
		\end{cases}
		\label{eq:2.31}
	\end{equation}
	so that $a(\lambda)$ and $b(\lambda)$ are both analytic in $\mathbb{C}\setminus\Sigma$, which
	is essential for the numerical algorithms discussed below.
	
	To obtain the scattering data, we choose  a matching point as $x_M\in(-L,L)$.
	By System \eqref{eq:lax}, the left Jost matrix is propagated forward from $-L$ to $x_M$, whereas the right
	Jost matrix is propagated backward from $L$ to $x_M$.
	The initial data are
	\begin{align}
	\tilde{\varPsi}_{-}(-L,\lambda)=\begin{pmatrix}
			1&1\\[1mm]
			\rho_{1-}(\lambda)&
			\rho_{2-}(\lambda)
		\end{pmatrix}
		e^{-\gamma_-(\lambda) L \sigma_3},\ \ 
		\tilde{\varPsi}_{+}(L,\lambda)=\begin{pmatrix}
			1&1\\[1mm]
			\rho_{1+}(\lambda)&
			\rho_{2+}(\lambda)
		\end{pmatrix}
		e^{\gamma_+(\lambda) L \sigma_3}.
		\label{eq:initial}
	\end{align}
	Because of the existence of transform~\eqref{gauge},
	numerically, the scattering matrix is therefore computed from
	\begin{equation}
		S(\lambda)=\tilde{\varPsi}_{+}^{-1}(x_M,\lambda)e^{i(B_+-B_-)x_M\sigma_3}\tilde{\varPsi}_{-}(x_M,\lambda).
	\label{initialS}	
	\end{equation}
	
	It is worth noting that unlike in zero-boundary-value problem, the asymptotic modes for general step-like oscillatory backgrounds depend on the background parameters on each side, and the corresponding exponential factors may exhibit different growth and decay rates in the complex spectral plane. Directly computing Expression~\eqref{initialS} may lead to loss of numerical accuracy due to the possible ill-conditioning and round-off errors caused by large or oscillatory far-field factors, particularly in the computation of discrete eigenvalues and spectral derivatives. To reduce these difficulties, we consider to remove the far-field exponential behavior and propagate the resulting normalized Jost matrices. That is to say, for side $s\in\{-,+\}$, introducing the transform
	\begin{equation}
		P_s(x,\lambda)=\tilde{\varPsi}_s(x,\lambda)e^{-\gamma_s(\lambda) x \sigma_3}.
		\label{eq:nodal_jost_factorization}
	\end{equation}
	we have
	\begin{equation}\label{eq:nodal_propagator}
		\partial_x P_s
		=
		\widetilde X_s(x,\lambda)P_s-
		\gamma_s(\lambda)P_s\sigma_3,
	\end{equation}
	with the initial conditions
	$$
	P_-(-L,\lambda)=\begin{pmatrix}
		1&1\\[1mm]
		\rho_{1-}(\lambda)&
		\rho_{2-}(\lambda)
	\end{pmatrix},\ \ 
	P_+(L,\lambda)=\begin{pmatrix}
		1&1\\[1mm]
		\rho_{1+}(\lambda)&
		\rho_{2+}(\lambda)
	\end{pmatrix}.
	$$
	It is noticed that we need to use $P_s(sL,\lambda)=I$ for a zero-background side \(A_s=0\).
	Consequently,
	\begin{equation}		S(\lambda)=e^{-x_M\gamma_+(\lambda)\sigma_3}P_+^{-1}(x_M,\lambda)e^{i(B_+-B_-)x_M\sigma_3}P_-(x_M,\lambda)
		e^{x_M\gamma_-(\lambda)\sigma_3}.
		\label{eq:numericalS}
	\end{equation}
    To simplify the computation, usually choosing the matching point \(x_M=0\), we have
    	\begin{equation}		
    		S(\lambda)=P_+^{-1}(0,\lambda)P_-(0,\lambda).
    	\label{eq:nodal_jost_reconstruction}
    \end{equation}

	\subsection{Fourth-order commutator-free Magnus method}
	
	We first introduce a CFM4 method to numerically compute $P_+(0,\lambda)$ and 
	$P_-(0,\lambda)$.
	The standard Magnus method approximates the solution of the linear system
	\begin{equation}
		Y'(x)=A(x)\,Y(x),\qquad Y(x_0)=Y_0,
	\end{equation}
	over one step of length $h$ by a single exponential matrix
	\begin{equation}
		Y_{n+1}=\exp\!\bigl(\Omega^{[p]}(h)\bigr)\,Y_n,
	\end{equation}
	where $\Omega^{[p]}(h)$ is a $p$th-order truncation of the Magnus series, which contains
	the nested commutators~\cite{Blanes2009}.  Commutator-free methods avoid the explicit
	construction of commutators by replacing the single exponential with a product of
	several exponential matrices~\cite{Blanes2009}:
	\begin{equation}\label{eq:CF-product}
		Y_{n+1} = \exp\!\bigl(h\,a_1\tilde{A} _1\bigr)\,
		\exp\!\bigl(h\,a_2\tilde{A}_2\bigr)\cdots
		\exp\!\bigl(h\,a_r\tilde{A}_r\bigr)\,Y_n,
	\end{equation}
	where $\tilde{A}_i\ (i=1,2,...,r)$ is a linear combination of the coefficient matrix $A(x)$
	evaluated at selected nodes inside the step, and the scalar weights $a_i$ are
	chosen so that the Baker-Campbell-Hausdorff formula of the product
	matches the Magnus series up to the desired order.  Because every factor in
	\eqref{eq:CF-product} is the exponential of a single matrix lying in the same
	Lie algebra as $A(x)$, the Lie-group structure of the exact flow is
	preserved.

	In what follows, we present the CFM4 procedures for propagation from both the left and right boundaries. For System~\eqref{eq:lax}, we introduce the grid points
	$$
	x_{s,k}=s\bigl(L-kh_s\bigr),\qquad k=0,1,\ldots,N, 
	$$
    with uniform step size $h_s=(L-s x_M)/N$.
	The signed step size is
	$$
	\Delta x_s=x_{s,k+1}-x_{s,k}=-s h_s,
	$$
	which is positive for the left propagation and negative for the right propagation. On each oriented step from \(x_{s,k}\) to \(x_{s,k+1}\), we first evaluate the potential
	at the two Gauss--Legendre points
	\begin{equation}
		x_{s,k}^{(1)} = x_{s,k}+\Bigl(\tfrac12-\tfrac{\sqrt{3}}{6}\Bigr)\Delta x_s,\qquad
		x_{s,k}^{(2)} = x_{s,k}+\Bigl(\tfrac12+\tfrac{\sqrt{3}}{6}\Bigr)\Delta x_s,
	\end{equation}
	and form the linear combinations
	\begin{equation}\label{CFMpoint}
		\overline{X}_{s,k,1} = \alpha\,\tilde{X} _{s,k,1}+\beta\,\tilde{X}_{s,k,2},\qquad
		\overline{X}_{s,k,2} = \beta\,\tilde{X}_{s,k,1}+\alpha\,\tilde{X}_{s,k,2},
	\end{equation}
	where $\tilde{X} _{s,k,1}=\tilde{X}_s(x_{s,k}^{(1)},\lambda)$, $\tilde{X}_{s,k,2}=\tilde{X}_s(x_{s,k}^{(2)},\lambda)$ and
	\begin{equation}
		\alpha=\frac{3+2\sqrt{3}}{12},\qquad
		\beta =\frac{3-2\sqrt{3}}{12}.
	\end{equation}
	Let $\tilde{\varPsi}_{s,k}$ and $P_{s,k}$ be numerical approximations of $\tilde{\varPsi}_s(x_{s,k}, \lambda)$ and $P_s(x_{s,k},\lambda)$, respectively.
	The step from $k$ to $k+1$ is then computed by the product of two exponentials
	\begin{equation}\label{eq:CF4-step1}
		\tilde{\varPsi}_{s,k+1} = \exp\!\Bigl(\Delta x_s\overline{X}_{s,k,2}\Bigr)\,
		\exp\!\Bigl(\Delta x_s\overline{X}_{s,k,1}\Bigr)\,\tilde{\varPsi}_{s,k},
	\end{equation}
	Since $\tilde{\varPsi}_s(x_{s,k},\lambda)=P_s(x_{s,k},\lambda)e^{\gamma_s(\lambda) x_{s,k} \sigma_3}$,
	applying~\eqref{eq:CF4-step1} and~\eqref{eq:nodal_propagator}, we have
	\begin{equation}\label{eq:CF4-step}
		P_{s,k+1}
		=
	   \exp\!\bigl(\Delta x_s\overline X_{s,k,2}\bigr)
	    \exp\!\bigl(\Delta x_s\overline X_{s,k,1}\bigr)
		P_{s,k}
		\exp\bigl(-\Delta x_s\gamma_s(\lambda)\sigma_3\bigr),
	\end{equation}
	where the global error of \eqref{eq:CF4-step} is $\mathcal{O}(h^{4})$ when \(\tilde X_s(x,\lambda)\) is sufficiently smooth.
	
	Because we need to repeatedly evaluate $S(\lambda)$ for
	thousands of values of the spectral parameter $\lambda$,
	it is still significant to reduce the cost of computing the matrix exponential.
	It is noted that the matrices 
	$\overline{X} _{s,k,1}$ and $\overline{X} _{s,k,2}$ are traceless,  so the matrix
	exponential can be evaluated analytically.  For a $2\times 2$ matrix
	\[
	A=\begin{pmatrix}a &b\\ c &-a\end{pmatrix},
	\]
	we have $A^{2}=(a^{2}+bc)I$, where $I$ is the identity matrix, so that
	$\exp(A)$ can be evaluated in closed form
	\begin{equation}\label{matrixexp}
		\exp(A)
		=
		\cosh(d)I+\frac{\sinh(d)}{d}A,
		\qquad \text{with}\
		d^2=a^2+bc.
	\end{equation}
	If $d$ is close to $0$ (e.g., $|d|<10^{-12}$), then we use the first three terms
	of the Taylor expansion to approximate $\frac{\sinh(d)}{d}$.  Therefore, for a given
	$\lambda$, the computational cost for each propagation is \(O(N)\).

	\subsection{Chebyshev spectral collocation method}
	\label{sec:nodal_chebyshev}
	
	The CFM4 method can alternatively be replaced by a Chebyshev spectral collocation method. The method is based on the Chebyshev--Gauss--Lobatto interpolation of the Volterra integral form of System \eqref{eq:lax}~\cite{Elgindy2009}. For intervals $[-L, x_M]$ and $[x_M, L]$, we introduce transforms
	\begin{equation}
		x=c_s+d_st, \ \  -1\leq t\leq1,
	\end{equation}
	respectively, with $c_s=\frac{x_M+sL}{2}$ and $d_s=\frac{x_M-sL}{2}$.
	Then we get $x(-1)=-L$ for the left propagation,  whereas $x(-1)=L$ for the right propagation.
	Define
	\begin{equation}
		\hat{X}_s(t,\lambda)
		=
		\widetilde X_s(c_s+d_st,\lambda),
		\label{eq:nodal_mapped_coefficient}
	\end{equation}
	Eq.~\eqref{eq:nodal_propagator} becomes
	\begin{equation}
		\frac{\partial P_s}{\partial t}
		=
		d_s	\left[\hat X_s(t,\lambda)P_s-
		\gamma_s(\lambda)P_s\sigma_3\right],
		\label{eq:nodal_mapped_ode}
	\end{equation}
	with the initial condition $P_{s,0}(\lambda)=\tilde{\varPsi}_s(sL,\lambda)e^{-sL\gamma_s(\lambda)\sigma_3}$.
	Integrating Eq.~\eqref{eq:nodal_mapped_ode} from $-1$ to $t$, we obtain a second-kind Volterra integral equation as
	\begin{equation}
		P_s(t,\lambda)
		=
		P_{s,0}(\lambda)
		+
		d_s
		\int_{-1}^{t}\left[
		\hat{X}_s(\tau,\lambda)P_s(\tau,\lambda)-
		\gamma_s(\lambda)P_s(\tau,\lambda)\sigma_3\right]\dd\tau, \ \  t\in[-1,1],
		\label{eq:nodal_volterra}
	\end{equation}
    where the initial condition $P_{s,0}(\lambda)$ is exactly given via $t=-1$.
	
	Let the Chebyshev--Lobatto points in $[-1,1]$ be
	\begin{equation}
		t_k
		=
		-\cos\left(\frac{k\pi}{N}\right),
		\qquad k=0,\ldots,N.
		\label{eq:nodal_chebyshev_points}
	\end{equation}
	Let $\ell_j(t)$ denote the Lagrange interpolation basis polynomial associated with the Chebyshev points:
	\begin{equation}
		\ell_j(t_k)=\delta_{jk},
		\qquad
		j,k=0,\ldots,N.
		\label{eq:nodal_cardinal_property}
	\end{equation}
	For a sufficiently smooth matrix-valued function
	$F$, its degree-$N$ interpolant is
	\begin{equation}
		\mathcal I_N[F](t)
		=
		\sum_{j=0}^{N}F(t_j)\ell_j(t).
		\label{eq:nodal_interpolant}
	\end{equation}
	
At the Chebyshev points, we compute the integration matrix $Q_N$ for different $\ell_j(t)$, where its elements are
	\begin{equation}
		(Q_N)_{kj}
		=
		\int_{-1}^{t_k}\ell_j(\tau)\,\dd\tau,
		\qquad
		j,k=0,\ldots,N.
		\label{eq:nodal_integration_matrix}
	\end{equation}
	It follows that
	\begin{equation}
		\int_{-1}^{t_k}F(\tau)\,\dd\tau
		\approx
		\sum_{j=0}^{N}
		(Q_N)_{kj}F(t_j),
		\label{eq:nodal_integration_rule}
	\end{equation}
	and when $k=0$, 
	\begin{equation}
		( Q_N)_{0j}=0,
		\qquad j=0,\ldots,N.
		\label{eq:nodal_first_row_zero}
	\end{equation}
	It is noticed that the matrix $Q_N$ depends only on $N$ and $t_k$, therefore it needs to be constructed only once and reused for all spectral parameters $\lambda$.

    Then we consider the discretized matrices
	\begin{equation}
		P_{s,k}(\lambda)
		=
		P_s(t_k,\lambda),
		\qquad
		\hat{X}_{s,k}(\lambda)
		=
		\hat{X}_s(t_k,\lambda).
		\label{eq:nodal_matrix_values}
	\end{equation}
	Applying Eq.~\eqref{eq:nodal_integration_rule} to
	Eq.~\eqref{eq:nodal_volterra}, we derive the discretization forms of the Volterra integral equation as
	\begin{equation}
		P_{s,k}
		=
		P_{s,0}
		+
		d_s
		\sum_{j=0}^{N}
		( Q_N)_{kj}
		\left[\hat{X}_{s,j}P_{s,j}-
		\gamma_s(\lambda)P_{s,j}\sigma_3\right],
		\qquad
		k=0,\ldots,N.
		\label{eq:nodal_discrete_volterra}
	\end{equation}
	
    By defining
	\begin{equation}
		\bm P_s
		=
		\begin{pmatrix}
			P_{s,0}\\
			P_{s,1}\\
			\vdots\\
			P_{s,N}
		\end{pmatrix}
		\in
		\mathbb C^{2(N+1)\times2},
		\label{eq:nodal_stacked_propagator}
	\end{equation}
	and the block-diagonal matrix
	\begin{subequations}\label{eq:nodal_block_coefficient}
	\begin{align}
	&	\bm M_{s}(\lambda)
		=
		\operatorname{diag}
		\left(
		\hat{X}_{s,0}(\lambda)-\gamma_s(\lambda)I_2,
		\hat{X}_{s,1}(\lambda)-\gamma_s(\lambda)I_2,
		\ldots,
		\hat{X}_{s,N}(\lambda)-\gamma_s(\lambda)I_2
		\right),\\
	&\bm N_{s}(\lambda)
	=
	\operatorname{diag}
	\left(
	\hat{X}_{s,0}(\lambda)+\gamma_s(\lambda)I_2,
	\hat{X}_{s,1}(\lambda)+\gamma_s(\lambda)I_2,
	\ldots,
	\hat{X}_{s,N}(\lambda)+\gamma_s(\lambda)I_2
	\right),
	\end{align}
    \end{subequations}
	then Eqs.~\eqref{eq:nodal_discrete_volterra} can be written in the compact form
	\begin{subequations}\label{eq:nodal_block_system}
	\begin{align}
		&\mathcal A^{(1)}_{s}
		\bm \left(\bm P_{s}\right)_1
		=
		\bm 1_{N+1}\otimes \left(P_{s,0}\right)_1,\\
		&\mathcal A^{(2)}_{s}
		\bm \left(\bm P_{s}\right)_2
		=
		\bm 1_{N+1}\otimes \left(P_{s,0}\right)_2,
	\end{align}
	\end{subequations}
	with 
	$$
	\mathcal A^{(1)}_{s}=I_{2(N+1)}-
	d_s\left(Q_N\otimes I_2\right)\bm M_s(\lambda),\ \ 
	\mathcal A^{(2)}_{s}=I_{2(N+1)}-
	d_s\left(Q_N\otimes I_2\right)\bm N_s(\lambda),
	$$
	where
	$\bm 1_{N+1}=(1,\ldots,1)^{T}$ and the symbol
	$\otimes$ denotes the Kronecker product, $\left(\ \right)_{1,2}$ indicates the first or second column of the matrix.
	By numerically solving the linear system~\eqref{eq:nodal_block_system}, we get
    \begin{equation}
		P_s(x_M,\lambda)=P_{s,N}(\lambda),
		\label{eq:nodal_match_propagator}
	\end{equation}
    and the scattering matrix $S(\lambda)$, which have a computational cost of \(O(mN^2)\) for each propagation if an iterative solver is used, where $m$ is the number of iterations.
    
    We also note that at each Chebyshev point $x_{s,k}$,
	\begin{equation}
		\hat{X}_{s,k}(\lambda)
		=Q_{s,k}-
		i\mu_s(\lambda)\sigma_3,
		\label{eq:nodal_parameter_decomposition}
	\end{equation}
	where
	\begin{equation}
		 Q_{s,k}
		=
		\begin{pmatrix}
			0
			&
			q(x_{s,k})e^{2i B_sx_{s,k}}
			\\[1mm]
			\sigma q^*(x_{s,k})e^{-2i B_sx_{s,k}}
			&
			0
		\end{pmatrix}.
		\label{eq:nodal_potential_matrix}
	\end{equation}
	The matrices $Q_{s,k}$ are independent of $\lambda$ and can be precomputed. Namely, for each new spectral parameter, $\hat{X}_{s,k}$ are updated only through the constant diagonal term
	$-i\mu_s(\lambda)\sigma_3$.

\subsection{Stable computation of the discrete spectrum via Wronskian}
	
    For both  CFM4 and Chebyshev spectral collocation methods considered above,  
    the reconstruction formula~\eqref{eq:nodal_jost_reconstruction} may still be serious ill-conditioning near a discrete spectrum and large $L$.  To avoid directly evaluating \(a(\lambda)\), we exploit the linear dependence of the two decaying Jost columns at a discrete spectrum. Namely,
    taking $x_M=0$, we can evaluate \(a(\lambda)\)  using only the two decaying
    columns $\left(P_{-,N}\right)_1$ and $\left(P_{+,N}\right)_2$, i.e.,
    the zeros of $a(\lambda)$ coincide with the zeros of the Wronskian  $\det \bigl(\left(P_{-,N}\right)_1\ \left(P_{+,N}\right)_2\bigl)$, or
\begin{equation}
	a(\lambda)
	=
	-\frac{A_+e^{\mathrm{i}\phi_+}}
	{2\gamma_+(\lambda)}
	\det \bigl(\left(P_{-,N}\right)_1\ \left(P_{+,N}\right)_2 \bigl),
	\label{eq:a_direct_wronskian}
\end{equation}
Since the coefficient matrix $\tilde{X}_s (x,\lambda)$ of the spectral problem is
traceless, here we have used the condition that the determinant of a Jost matrix is independent of \(x\), namely,
\begin{equation}
	\det \bigl(\left(P_{+,N}\right)_1\ \left(P_{+,N}\right)_2 \bigl)
	=
	\det \tilde{\varPsi}_{+}(L,\lambda)
	=
	-\frac{2\gamma_+(\lambda)}{A_+}e^{-\mathrm{i}\phi_+}.
	\label{eq:background_basis_determinant}
\end{equation} 
It is noted that $\det \bigl(\left(P_{+,N}\right)_1\ \left(P_{+,N}\right)_2 \bigl)=1$ if $A_+=0$.
At a simple discrete eigenvalue \(\lambda_j\), or
\(a(\lambda_j)=0\), we have
\begin{equation}
	\left( P_{-,N}(\lambda_j)\right)_1
	=
	b(\lambda_j)\left( P_{+,N}(\lambda_j)\right)_2.
	\label{eq:dependent_jost_columns}
\end{equation}
Thus, \(b(\lambda_j)\) can also be computed using the two stable
columns. Besides, $a'(\lambda_j)$ is treated in the same manner, see Section~4.

	\section{Discrete-spectrum search and computation of norming coefficient}
	\label{spectrum search}

	The reflection coefficient $r(\lambda)$ defined in \eqref{eq:reflectiondefinition} on the real component of the continuous spectrum can be straightforwardly computed from \eqref{eq:numericalS}. In the focusing case ($\sigma=-1$), its boundary values
	on both shores of the vertical branch cuts
	$\Sigma_-^{\rm f}\cup\Sigma_+^{\rm f}$ are obtained
	from the corresponding boundary values of $S(\lambda)$,
	as described in Section~4.3.

    Apart from the usual non-embedded discrete eigenvalues, the ZS spectral problems with step-like oscillatory backgrounds may admit spectral singularities. Thus, in what follows, we will discuss the numerical search methods for the two different classes of discrete spectra, and present the computation of corresponding norming coefficients. Throughout this paper,
	we always assume that  all non-embedded discrete eigenvalues and spectral singularities are well separated and numerically distinguishable.

	\subsection{Non-embedded discrete spectra}
	
	Non-embedded discrete eigenvalues are zeros of the scattering coefficient $a(\lambda)$, corresponding to square-integrable bound states of the ZS system.
	When $\lambda\notin\SigmaSpec$, $a(\lambda)$
	is numerically computed as an analytic function on each connected component of the $\lambda$-plane.
	To reduce the computational cost, 
	we exploit the spectral symmetries
	of the ZS problem and the self-adjointness of its defocusing
	reduction.  Accordingly, in the defocusing case, the discrete-spectrum search is restricted to the real spectral gap of
	\(\SigmaSpec^{\rm df}\), whereas in the focusing case it is sufficient
	to search the upper half-plane, since the eigenvalues in the
	lower half-plane are determined by symmetry.

	They are located by the following three-stage search:
	
	1. \textbf{Coarse scan}:
	We consider some rectangular search boxes
	\[
	\Omega_j=[a_j,b_j]\times i[c_j,d_j]\subset\C^+\cup\R, \  j=1,2,...,J
	\]
	where $\C^+$ is the upper-half complex plane, $a_j,b_j,c_j,d_j$ may depend on the parameters
	$\sigma$, $A_s$ and $B_s$, so that all potential discrete spectra locate in $\Omega_j$.
	When $\sigma=1$, we usually only need to set $c_j=d_j=0$ and treat $\Omega_j$ as a real interval.
	
	For every search box $\Omega_j$, $S(\lambda)$ and $a(\lambda)$ 
	at point $\lambda_{mn}$ are computed using the methods in Section~3, where $\lambda_{mn}=a_j+m h_r+(c_j+n h_i)i$,
	($m=0,1,....,N_r, n=0,1,....,N_i$) and
	\[
	h_r=(b_j-a_j)/N_r,\ \  h_i=(d_j-c_j)/N_i.
	\]
	Here $h_r$ and  $h_i$ are small enough so that there is at most one resolved eigenvalue in each local grid neighborhood. 
	Then we extract all local minima of $|a(\lambda)|$ as seeds
	(if there are no local minima, we select the global minimum).
	Each local minimum is paired with the finite neighboring grid point having the smallest value. This pair provides the two initial values
	$(\lambda^{(0)},\lambda^{(1)})$ for the following  complex-secant iteration.
	
	Additionally, to avoid confusion between different discrete spectra and
	spectral singularities or continuous spectrum,
	all search points whose distance to the continuous spectrum is
	less than a threshold value (e.g., $10^{-3}$) will be skipped.
	
	2. \textbf{Local root search}:
	To find the zeros of $a(\lambda)$, we use the secant method in the complex plane. For the seeds
	$(\lambda^{(0)},\lambda^{(1)})$, the iterative formula 
	\begin{equation}
		\lambda^{(n+1)}=\lambda^{(n)}-
		a(\lambda^{(n)})
		\frac{\lambda^{(n)}-\lambda^{(n-1)}}
		{a(\lambda^{(n)})-a(\lambda^{(n-1)})}.
		\label{eq:secant}
	\end{equation}
	is used, and a root $\lambda_*$ is accepted as converged only when both
	\begin{equation}
		|\lambda^{(n+1)}-\lambda^{(n)}|
		\leq \varepsilon_0,
		\qquad
		|a(\lambda^{(n+1)})|\leq\varepsilon_1
		\label{eq:convergencecriteria}
	\end{equation}
	are satisfied and the root resides inside the search grid, where $\varepsilon_0$ and $\varepsilon_1$ are small thresholds.
	
	3. \textbf{Local argument-principle confirmation}: 
	The selected discrete spectra
	should be further verified using the contour-counting method.
	Via the analyticity of $a(\lambda)$, for a sufficiently small circle contour centered at the selected discrete spectrum $\lambda_* $
	that does not intersect the continuous spectrum or pass through a zero,
	the number of zeros of $a(\lambda)$ is computed by the argument principle
	\begin{equation}
		N_{\lambda_*}
		=
		\frac{1}{2\pi i}
		\oint \frac{a'(\lambda)}{a(\lambda)}\,\dd\lambda
		=
		\frac{1}{2\pi}
		\Delta\arg a(\lambda).
		\label{eq:argument_principle}
	\end{equation}
	Specifically, for the uniform points on the counterclockwise circle 
	\begin{equation}
		\lambda_k=\lambda_*+re^{\mathrm{i}\theta_k},
	\end{equation}
	where $\theta_k=\frac{2\pi k}{N_\theta}, (k=0,1,...,N_\theta)$, $r$ is the radius, $N_{\lambda_*}$ is numerically approximated by
	\begin{equation}
		\frac{1}{2\pi}
		\sum_{k=0}^{N_\theta-1}
		\arg
		\left(
		\frac{a(\lambda_{k+1})}{a(\lambda_k)}
		\right).
		\label{eq:discrete_winding}
	\end{equation}
	Here \(N_\theta\) should be large enough to avoid significant phase increments. For a simple zero, we 
	will find that $N_{\lambda_*}$ is approximately equal to $1$. A higher integer $N_{\lambda_*}$ indicates a multiple zero if the circle does not enclose any other unresolved zero.
	Therefore, we can numerically determine the multiplicity of discrete spectra
	and the possible spurious roots.

	\subsection{Computation of $S'(\lambda_*)$ and norming coefficient}
	
	\subsubsection{CFM4 method}
	
	In order to obtain $S'_{11}(\lambda_j)$ and the associated norming coefficient $c_j$, we consider the following expanded ODE system
	\begin{equation}
		\begin{pmatrix}
			\tilde{\varPsi_s}\\
			\partial_\lambda\tilde{\varPsi}_s
		\end{pmatrix}_x
		=
		\begin{pmatrix}
			\tilde{X_s}&0\\
			\partial_\lambda\tilde{X_s}&\tilde{X_s}
		\end{pmatrix}
		\begin{pmatrix}
			\tilde{\varPsi}_s\\
			\partial_\lambda\tilde{\varPsi}_s
		\end{pmatrix}.
		\label{expandedODE}
	\end{equation}
	To efficiently solve the above ODE system, we need to avoid computation of the $4\times4$ matrix exponential.
	For a step from $x_{s,k}$ to $x_{s,k+1}$ of step size $h_s$, via~\eqref{CFMpoint} and~\eqref{matrixexp},
	defining
	\begin{equation}
		E_{s,k,l}(\lambda)
		=
		\exp\!\left(\Delta x_s\overline{X}_{s,k,l}\right),
		\qquad l=1,2,
	\end{equation}
	we have 
	\begin{equation}
		E_{s,k,l}(\lambda)=\cosh(\eta)I+\Delta x_s\frac{\sinh(\eta)}{\eta}\overline{X}_{s,k,l}.
	\end{equation}
	where $\eta=\eta_{s,k,l}(\lambda)$ satisfies
	$\eta^{\,2}=-(\Delta x_s)^2\det(\overline{X}_{s,k,l})$.
	Differentiating $E_{s,k,l}(\lambda)$ with respect to $\lambda$ gives
	\begin{equation}
		\partial_\lambda E_{s,k,l}=-\frac{(\Delta x_s)^2\mu_s}{4}\frac{\sinh(\eta)}{\eta}I-\frac{(\Delta x_s)^3\mu_s}{4}\frac{\eta\cosh (\eta)-\sinh (\eta)}{\eta^3}\overline{X}_{s,k,l}-i\Delta x_s\frac{\sinh(\eta)}{2\eta}\sigma_3.
		\label{eq:expderivative}
	\end{equation}
	We use the Taylor expansion to approximate the above fractions if $\eta$ is close to $0$. 
	
	Replacing \(\tilde{\varPsi}_s(x_{s,k},\lambda)\) with $P_s(x_{s,k},\lambda)$,  System~\eqref{expandedODE} is propagated simultaneously through
	\begin{align}
		P_{s,k+1}
	=
	E_{s,k,2}
	E_{s,k,1}
	P_{s,k}
	\exp\bigl(-\Delta x_s\gamma_s(\lambda)\sigma_3\bigr),
   \end{align}
	and
	\begin{align}
		    \nonumber
			\partial_\lambda P_{s,k+1}=	&\partial_\lambda E_{s,k,2}E_{s,k,1}P_{s,k}
			\exp\bigl(-\Delta x_s\gamma_s(\lambda)\sigma_3\bigr)+E_{s,k,2}	\partial_\lambda E_{s,k,1}P_{s,k}
			\exp\bigl(-\Delta x_s\gamma_s(\lambda)\sigma_3\bigr)+\\\nonumber
			&E_{s,k,2}E_{s,k,1}	\partial_\lambda P_{s,k}\exp\bigl(-\Delta x_s\gamma_s(\lambda)\sigma_3\bigr)-\\
			&	\Delta x_s \gamma_s'(\lambda)E_{s,k,2}E_{s,k,1} P_{s,k}\sigma_3\exp\bigl(-\Delta x_s\gamma_s(\lambda)\sigma_3\bigr),
		\label{eq:tangentpropagation}
	\end{align}
	where 
	$\eta$, $\sinh(\eta)$ and $\cosh(\eta)$  for each $\lambda$ are evaluated only once and reused in the computation of both $E_{s,k,l}$ and
	$\partial_\lambda E_{s,k,l}$.
	
	Besides, for \(A_s>0\) and \(\gamma_s\neq 0\), the initial derivative data  are
	obtained from Eqs.~\eqref{eq:initial} and~\eqref{eq:nodal_jost_factorization} as
	\begin{equation}\label{eq:CMF4derivative}
		\partial_\lambda P_s(sL,\lambda)=	\frac{e^{-i\phi_s}}{A_s}\begin{pmatrix}
			0&0\\[1mm]
			i-\frac{\mu_s}{\gamma_s}&
			i+\frac{\mu_s}{\gamma_s}
		\end{pmatrix}.
	\end{equation}
	For $A_+=0$ or $A_-=0$, the initial derivative matrix on the corresponding side is the zero matrix.
	Finally, differentiating Eq.~\eqref{eq:numericalS}, we obtain $S'(\lambda)$. 
	Particularly, when $x_M=0$, we have
	\begin{equation}
		S'(\lambda)=P_+^{-1}(0,\lambda)\left[\partial_\lambda P_-(0,\lambda)-\partial_\lambda P_+(0,\lambda)S(\lambda)\right].
		\label{eq:Sderivative}
	\end{equation}
	Evaluating Eq.~\eqref{eq:Sderivative} at a confirmed simple
	discrete eigenvalue $\lambda_*\notin\Sigma$ yields
	$S'_{11}(\lambda_*)$ and
	the corresponding norming coefficient 
	\begin{equation}
		c_*=\frac{S_{21}(\lambda_*)}{S'_{11}(\lambda_*)}.
	\end{equation}
	Similarly, for large $L$, to avoid the ill-conditioning, 
	differentiating \eqref{eq:a_direct_wronskian}, we can also obtain
	\begin{equation}
		a'(\lambda_*)
		=
		\frac{
			W\bigl(\left(\partial_\lambda P_{-,N}(\lambda_*)\right)_1,\left( P_{+,N}(\lambda_*)\right)_2\bigr)
			+
			W\bigl(\left( P_{-,N}(\lambda_*)\right)_1,\left(\partial_\lambda P_{+,N}(\lambda_*)\right)_2\bigr)}
		{\det \tilde{\varPsi}_{+}(L,\lambda_*)}.
		\label{eq:a_prime_stable_columns}
	\end{equation}
	
	\subsubsection{Chebyshev spectral collocation method}
	
	$S'(\lambda)$ can also be obtained by
	differentiating the Volterra integral equation~\eqref{eq:nodal_volterra} directly. 
     We have
	\begin{align}
		\partial_\lambda P_{s}(t,\lambda)
		=& P'_{s,0}(\lambda)
		-
		d_s
		\int_{-1}^{t}\left[
		i\sigma_3
		P_s(\tau,\lambda)+
		\gamma_s'(\lambda)P_s(\tau,\lambda)\sigma_3\right]
		\dd\tau\nonumber\\
		&+d_s
		\int_{-1}^{t}
		\left[
	   \hat{X}_s(\tau,\lambda)\partial_\lambda P_s(\tau,\lambda)-
	   \gamma_s(\lambda)\partial_\lambda P_s(\tau,\lambda)\sigma_3
		\right]
		\dd\tau.
		\label{eq:nodal_tangent_volterra}
	\end{align}
	 This equation can be discretized  at the Chebyshev nodes as
	\begin{align}
	   P'_{s,k}
		={}&P'_{s,0}-
		d_s
		\sum_{j=0}^{N}
		(Q_N)_{kj}\left[
		i\sigma_3
		P_{s,j}+
		\gamma_s'(\lambda)P_{s,j}\sigma_3\right]\nonumber\\
		&+d_s
		\sum_{j=0}^{N}
		( Q_N)_{kj}
		\left[\hat{X}_{s,j}P'_{s,j}-
		\gamma_s(\lambda)P'_{s,j}\sigma_3\right],
		\hspace{1cm}
		k=0,\ldots,N.
		\label{eq:nodal_tangent_discretization}
	\end{align}
	Define $\bm P_{s,\lambda}
	=\partial_\lambda \bm P_s$,
    Eqs.~\eqref{eq:nodal_tangent_discretization} are rewritten as
		\begin{subequations}\label{eq:nodal_tangent_system}
		\begin{align}
			&\mathcal A^{(1)}_{s}
			\left(\bm P_{s,\lambda}\right)_1
			=
			\bm 1_{N+1}\otimes \left(P'_{s,0}\right)_1-
			d_s
			\left(
			Q_N\otimes (i\sigma_3+\gamma_s'(\lambda)I_2)
			\right)
			(\bm P_s)_1,\\
			&\mathcal A^{(2)}_{s}\left(\bm P_{s,\lambda}\right)_2
			=
			\bm 1_{N+1}\otimes \left(P'_{s,0}\right)_2-
			d_s
			\left(
			Q_N\otimes (i\sigma_3-\gamma_s'(\lambda)I_2)
			\right)
			(\bm P_s)_2,
		\end{align}
	\end{subequations}
	where  $\mathcal A^{(1)}_s$  and $\mathcal A^{(2)}_s$ are the same as the coefficient matrices of linear system~\eqref{eq:nodal_block_system}.
	In particular, $\partial_\lambda P_{s}(x_M,\lambda)$ can be obtained by the last block element of matrix $\bm P_{s,\lambda}$.

		From Transform~\eqref{eq:nodal_jost_factorization}, we get
	\begin{align}
		\partial_\lambda \tilde{\varPsi}_{s}(x_M,\lambda)
		=
		\partial_\lambda P_{s}(x_M,\lambda)e^{\gamma_s(\lambda) x_M \sigma_3}
		+
		\gamma_s'(\lambda) x_M P_s(x_M,\lambda)\sigma_3 e^{\gamma_s(\lambda) x_M \sigma_3}.
		\label{eq:nodal_jost_derivative}
	\end{align}
	Via Expressions~\eqref{eq:Sderivative}-\eqref{eq:a_prime_stable_columns} for $x_M=0$, we get 
	 $S'_{11}(\lambda_*)$ and $c_*$ for the simple discrete eigenvalue $\lambda_*\notin\Sigma$.

	\subsection{Spectral singularities}
	
	In the following,  we will numerically
	compute the zeros of $a(\lambda)$ lying on the continuous spectrum $\SigmaSpec$ to obtain the spectral singularities of System~\eqref{eq:akns}.
    In contrast to a non-embedded discrete eigenvalue,
	the corresponding solution generally has a nondecaying far-field
	component and does not belong to $L^2(\mathbb R)$.
	On $\Sigma$, at least one of the far-field roots has zero real part,
	so its sign cannot be fixed by requiring $\operatorname{Re}\gamma_s>0$
	at the spectral point itself. 
	In order to compute $S(\lambda)$ and
	$a(\lambda)=S_{11}(\lambda)$ on the same Riemann sheet when $\lambda$
	lies on or near the continuous spectrum, we track both roots
	$\gamma_-$ and $\gamma_+$ as follows.

	Let each scanned segment of $\Sigma$ be parameterized by a real
	variable $\tau\in[0,1]$:
	\begin{equation}
		\lambda(\tau)=
		\begin{cases}
			R_l+(R_r-R_l)\tau,
			&\text{for a real segment},\\[1mm]
			B_s+i\bigl[y_l+(y_r-y_l)\tau\bigr],
			&\text{for a vertical segment},
		\end{cases}
		\label{eq:embedded_parameterization}
	\end{equation}
	where $R_l<R_r$ and $-A_s\leq y_l<y_r\leq A_s$ are selected for the segment under consideration. The parameterization $B_s+iA_s\tau$ corresponds to its upper half; the lower half is
	included by taking $y_l=-A_s$ and $y_r=0$.
	For focusing data with $B_-\neq B_+$, the real axis can be divided
	at $\min\{B_-,B_+\}$ and $\max\{B_-,B_+\}$, with the unbounded
	intervals replaced numerically by finite search segments.
	Each vertical band is divided at its intersection with the real axis
	and at any branch point of either background lying on that band.
	For the defocusing case, the continuous spectrum on the real axis may have two connected components. 
	If bands overlap, the coincident segments need only be scanned once
	for each prescribed pair of root values.

	Let \(n(\tau)\) denote a unit normal to the oriented scan segment, i.e.,
	\begin{equation}
		n=
		\begin{cases}
			i,&\text{on a real segment oriented to the right},\\
			-1,&\text{on a vertical segment oriented upwards}.
		\end{cases}
	\end{equation}
	For a shore index $\delta\in\{-1,+1\}$, introduce the reference point
	\begin{equation}
		\lambda_\epsilon^{[\delta]}(\tau)
		=\lambda(\tau)+\epsilon\delta n(\tau),\qquad \epsilon>0.
	\end{equation}
	The corresponding boundary value of each square root is
	\begin{equation}
		\gamma_s^{[\delta]}(\lambda(\tau))
		=\lim_{\epsilon\to0^+}
		\gamma_s\bigl(\lambda_\epsilon^{[\delta]}(\tau)\bigr),
		\qquad s\in\{-,+\},
		\label{eq:gamma_boundary_value}
	\end{equation}
	where the reference root at the off-spectrum point is chosen with
	$\operatorname{Re}\gamma_s>0$. On the real axis, $\delta=+1$ and
	$\delta=-1$ correspond to the upper and lower shores, respectively.
	On an upward-oriented vertical segment they correspond to the left
	and right shores. On a vertical band belonging to one background, the other background need not have a purely imaginary root, and both roots must nevertheless be selected at the same reference point.
	
    Numerically, let
    $\gamma_s(\lambda)=\sqrt{\sigma A_s^2-\mu_s(\lambda)^2}$ be the
    principal square root,
    the shore value at the point $\lambda\in\Sigma$ is selected by
    \begin{equation}
    	\gamma_s^{[\delta]}(\lambda)
    	=\underset{\zeta\in\{\gamma_s(\lambda),-\gamma_s(\lambda)\}}
    	{\operatorname{argmin}}
    	\left|\zeta-
    	\gamma_s\bigl(\lambda_\epsilon^{[\delta]}(\tau)\bigr)\right|.
    	\label{eq:gamma_sign_selection}
    \end{equation}
    Here the positive offset $\epsilon$ is small enough relative to the distances to branch points
    and other scan segments, and is used for sign selection only.
    With both reference roots fixed, the local Riemann sheet of the
    scattering matrix is uniquely determined. 
    
    However, in practice, it is unnecessary to propagate the Jost matrices separately on the two
    physical shores. 
    Via Expression~\eqref{eq:backgroundbasis}, we know that 
    changing the sign of
    one far-field root exchanges the two complete Jost columns satisfying 
    \begin{equation}
    \tilde{\varPsi}_s(x,-\gamma_s)=
    \tilde{\varPsi}_s(x,\gamma_s)\sigma_1.
    	\label{eq:embedded_column_exchange}
    \end{equation}
    where $\sigma_1$ is the Pauli matrix as
    \begin{equation}
    	\sigma_1=\begin{pmatrix}0&1\\1&0\end{pmatrix}.
    	\label{eq:embedded_permutation}
    \end{equation}
   
    Fix one reference shore $\delta\in\{-1,+1\}$ and determine
    $m_s\in\{0,1\}$ from
    \begin{equation}
    	\gamma_s^{[-\delta]}(\lambda)
    	=(-1)^{m_s}\gamma_s^{[\delta]}(\lambda),
    	\qquad s\in\{-,+\}.
    	\label{eq:embedded_shore_flip}
    \end{equation}
    The same off-spectrum reference point must be used for both roots when
    determining $m_-$ and $m_+$. It follows from
    Eq.~\eqref{eq:numericalS} that
    \begin{equation}
    	S^{[-\delta]}(\lambda)
    	=\sigma_1^{m_+}S^{[\delta]}(\lambda)\sigma_1^{m_-}.
    	\label{eq:embedded_shore_matrix}
    \end{equation}
    Thus the computation of the complete matrix $S^{[\delta]}$ supplies
    both physical boundary values. In particular,
    \begin{equation}
    	a^{[\delta]}(\lambda)=S^{[\delta]}_{11}(\lambda),
    \end{equation}
    and
    \[
    a^{[-\delta]}(\lambda)=S^{[\delta]}_{1+m_+,\,1+m_-}=
    \begin{cases}
    	S_{11}^{[\delta]}(\lambda),&\text{when} (m_-,m_+)=(0,0),\\
    	S_{12}^{[\delta]}(\lambda),&\text{when}(m_-,m_+)=(1,0),\\
    	S_{21}^{[\delta]}(\lambda),&\text{when}(m_-,m_+)=(0,1),\\
    	S_{22}^{[\delta]}(\lambda),&\text{when}(m_-,m_+)=(1,1),
    \end{cases}
    \]
    The other entries of $S^{[\delta]}$ are obtained similarly.
    In fact, in the focusing case, the two roots both change sign across an interior
    real segment. Only $\gamma_-$ changes sign across a vertical cut that
    belongs solely to the left background, and only $\gamma_+$ changes sign
    across a vertical cut that belongs solely to the right background.

    In this paper, the branch points for both the focusing and defocusing cases and small neighborhoods of intersections are excluded from the search. Thus the computations concern interior points where
    $\gamma_-\gamma_+\neq0$ and the corresponding scattering matrices are analytic on such
    a local sheet. 

	Based on this framework, we adopt a similar three-stage search procedure.
	
	\textbf{1. One-dimensional search on the continuous spectrum} 
	
	For each continuous-spectrum segment, choose one reference shore
	$\delta$, a positive integer $N_c$, and compute the complete matrix
	$S^{[\delta]}$ at
	$\lambda(\tau_{n_c})$, where $\tau_{n_c}=\frac{n_c}{N_c},\ n_c=0,1,\ldots,N_c$. From this same matrix,
	evaluate only the two physical-shore coefficients
	\begin{equation}
		\left|S^{[\delta]}_{11}
		\bigl(\lambda(\tau_{n_c})\bigr)\right|,
		\qquad
		\left|S^{[\delta]}_{1+m_+,\,1+m_-}
		\bigl(\lambda(\tau_{n_c})\bigr)\right|.
		\label{eq:embedded_one_matrix_scan}
	\end{equation}
	Then we find all discrete local minima from the
	grid points.
	Each discrete local minimum provides a seed for a bounded one-dimensional minimization on its neighboring parameter interval. For example, by
	the function \textit{fminbnd} in Matlab, we can minimize $\left|S_{11}^{[\delta]}\bigl(\lambda(\tau)\bigr)\right|^2$ or 
	$\left|S^{[\delta]}_{1+m_+,\,1+m_-}
	\bigl(\lambda(\tau)\bigr)\right|^2$.
	Then we retain $\lambda(\tau_c)$ as a potential spectral singularity when
	$\left|S_{11}^{[\delta]}\bigl(\lambda(\tau_c)\bigr)\right|<\epsilon_{seed}$.  
	However, a small minimum on the one-dimensional segment does not yet establish
	the existence of an embedded zero, so each candidate is examined in
	a two-dimensional neighborhood in the next step.
	
	\textbf{2. Local minimum verification}
	
	Let \(\lambda_c\in\Sigma\) be a candidate. A nearby complex zero is
	computed by solving $a(\lambda)=0$ in the disk $|\lambda-\lambda_c|<r$, whose boundary is
	\begin{equation}
		\lambda(\theta)
		=
		\lambda_c+re^{\mathrm{i}\theta},
		\qquad
		0\leq\theta\leq2\pi,
		\label{eq:lambda_circle}
	\end{equation}
	where the radius $r$ is chosen to avoid branch points and to separate neighboring candidates.
    The local branches of
	$\gamma_s^{[\delta]}(\lambda)$ are determined by Expression~\eqref{eq:gamma_sign_selection} from 
	\(\lambda_c\).
	
	Specifically,  we set $g_s=\gamma_s^{[\delta]}(\lambda_c)\neq0$ and
	$\Delta\lambda=\lambda-\lambda_c$. Since
	\begin{equation}
		\sigma A_s^2-\mu_s(\lambda)^2
		=g_s^2-2\mu_s(\lambda_c)\Delta\lambda-(\Delta\lambda)^2,
	\end{equation}
	the analytic continuation fixed by the value $g_s$ is
	\begin{equation}
		\gamma_s^{[\delta]}(\lambda)
		=g_s\sqrt{1-
			\frac{2\mu_s(\lambda_c)\Delta\lambda+(\Delta\lambda)^2}{g_s^2}}.
		\label{eq:embedded_local_continuation}
	\end{equation}
	For the radius $r$, we define the restriction
	\begin{equation}
		2|\mu_s(\lambda_c)|r+r^2<\frac12|g_s|^2.
		\label{eq:embedded_local_radius}
	\end{equation}
	It therefore gives a single-valued analytic root throughout the
	candidate disk, even when the disk crosses a cut drawn in the
	$\lambda$-plane. Besides,
	\begin{equation}
		\gamma_s^{[\delta]}(\lambda)
		=g_s-\frac{\mu_s(\lambda_c)}{g_s}\Delta\lambda
		+O((\Delta\lambda)^2),
		\label{eq:embedded_local_root_expansion}
	\end{equation}
	also gives the spectral derivative on the chosen sheet.
	
	For a fixed $\lambda_c$, the equation $a(\lambda) = 0$ can be solved by the complex
	secant iteration~\eqref{eq:secant}. Here we choose two distinct points inside the above disk as the initial pair. 
	Convergence requires both a small step and a small residual, as in
	\eqref{eq:convergencecriteria}. 
	We	denote the converged complex zero approximation by $\lambda_*$. Let $\Pi_{\Sigma_c}$ denote perpendicular projection onto the supporting line of the segment $\Sigma_c$, i.e.,
	\begin{equation}
		\Pi_{\Sigma_c}(\lambda_*)=
		\begin{cases}
			\operatorname{Re}\lambda_*,&\Sigma_c\subset\mathbb R,\\
			B_s+i\operatorname{Im}\lambda_*,
			&\Sigma_c\subset\Sigma_s^{\rm f}.
		\end{cases}
		\label{eq:embedded_projection}
	\end{equation}
	The candidate $\lambda_*$ is verified only when
	\begin{equation}
			|\lambda_*-\Pi_{\Sigma_c}(\lambda_*)|
			\leq\epsilon_0,\ \ 
			\left|a\bigl(\Pi_{\Sigma_c}(\lambda_*)\bigr)\right|
			\leq\epsilon_1.
		\label{eq:on_spectrum_condition}
	\end{equation}
	
	\textbf{3. Local argument-principle confirmation}
	
	As in the search for non-embedded eigenvalues, we numerically confirm each candidate and estimate its multiplicity. For a sufficiently small
	circle at the point $\lambda_*$, by~\eqref{eq:argument_principle} and~\eqref{eq:embedded_local_continuation} with
	$\lambda_c$ replaced by $\lambda_*$, we can compute the winding number of $a(\lambda)$ along the contour and 
	determine the possible spurious roots by using the contour-counting method.

	Finally, for a confirmed simple point, $S'(\lambda_*)$ can be obtained using the same formulas as for non-embedded discrete eigenvalues. For
	Eqs.~\eqref{eq:CMF4derivative} and~\eqref{eq:nodal_tangent_system} in CFM4 and Chebyshev methods, we only fix the local sheet, i.e.,
	\begin{equation}
		(\gamma_s^{[\delta]})'(\lambda)
		=-\frac{\mu_s(\lambda)}{\gamma_s^{[\delta]}(\lambda)},
		\qquad \gamma_s^{[\delta]}(\lambda)\neq0.
	\end{equation}
	Here, for two different shores $\pm\delta$, we still have
	    \begin{equation}
		\bigl(S^{[-\delta]}\bigr)'(\lambda)
		=\sigma_1^{m_+}\bigl(S^{[\delta]}\bigr)'(\lambda)\sigma_1^{m_-}.
	\end{equation}
	
   For the spectral singularity $\lambda_*$, we can obtain corresponding scattering data based on $S(\lambda_*)$ and $S'(\lambda_*)$ depending on the inverse problem.
   In addition, for both multipole non-embedded discrete spectral and multipole spectral singularities, the numerical methods in this paper can also be easily extended to obtain the scattering data.

	\section{Numerical experiments}
	\label{sec:experiments}
		
	To illustrate the effectiveness of the CFM4 method and the Chebyshev spectral collocation method, we assess the accuracy of the computed scattering data in the following four cases. We compute the $l^\infty$-norm of the error between the numerical and exact scattering data
	as 	
	\begin{align}
		E_{\lambda}(N)
		&=
		\max_{1\le j\le N_d}
		\left|
		\lambda_j^{N}
		-
		\lambda_j^{\mathrm{exact}}
		\right|,\ \ 
		E_{c}(N)=
		\max_{1\le j\le N_d}
		\frac{
			\left|
			c_j^{N}
			-
			c_j^{\mathrm{exact}}
			\right|
		}{
			\left|
			c_j^{\mathrm{exact}}
			\right|
		},
		\\[1ex]
		E_{r}(N)
		&=
		\max_{\lambda\in\SigmaSpec}
		\left|
		r^{N}(\lambda)
		-
		r^{\mathrm{exact}}(\lambda)
		\right|,
	\end{align}	
	where $N$ is the number of discrete points on both left and right side of propagation for two numerical methods, $N_d$ is the number of discrete spectra. The reason for choosing the relative error for the norming coefficient is that $c_j$ may be relatively large.
	Furthermore, the reflection coefficient is computed over the relevant portions of the real axis and any possible vertical branch. The computational interval along the real axis is truncated to $[-8,8]$.\\
	
	\textbf{1. Dark soliton data of the defocusing NLS equation } 
	
	The general analytical dark one-soliton solutions of the defocusing NLS equation with
	oscillatory phase background are~\cite{BaoTangXu2013}
	\begin{equation}
		q_d(x,t)=\bigl[a\tanh(a(x-vt-x_0))+i(v-k)\bigr]e^{i\left(kx-\omega t+\theta_0\right)},
		\label{darksoliton}
	\end{equation}
	with
	\begin{equation*}
		\omega=\frac{1}{2}k^2+a^2+(v-k)^2,
	\end{equation*}
	where the real constant $a>0$ is inversely proportional to the soliton width, the real constants $v$ and $k$ are the soliton velocity and wave number of the background, and $x_0$ and $\theta_0$ represent the shifts of the soliton in space and phase at $t=0$.
	For fixed $t$, we have
	\begin{equation}
		q_d(x,t)\rightarrow \sqrt{a^2+(v-k)^2}e^{i\left(-\omega t+\theta_0+\text{arg}\{\pm a+i(v-k)\}\right)}e^{ikx}, \ \  x\rightarrow \pm\infty.
	\end{equation}
	Comparison with Expression~\eqref{eq:step_boundary} gives
	\begin{equation}
		A_-=A_+=\sqrt{a^2+(v-k)^2},\qquad B_-=B_+=-\frac{k}{2},
	\end{equation}
	and
		\begin{equation}
		\phi_\pm=-\omega t+\theta_0+\text{arg}\{\pm a+i(v-k)\}.
	\end{equation}
	
\begin{figure}
	\centering
	\includegraphics[scale=0.37]{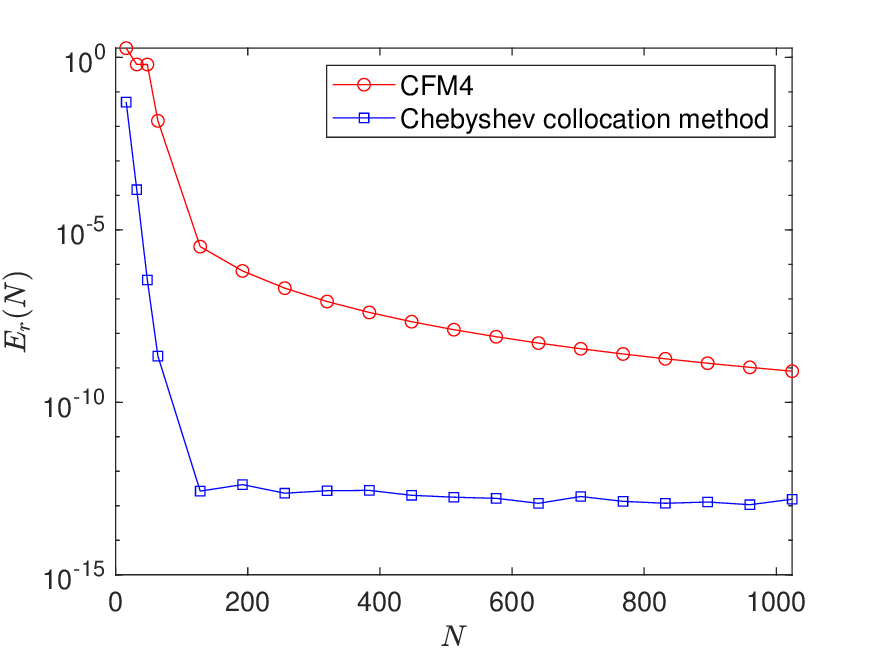}\includegraphics[scale=0.37]{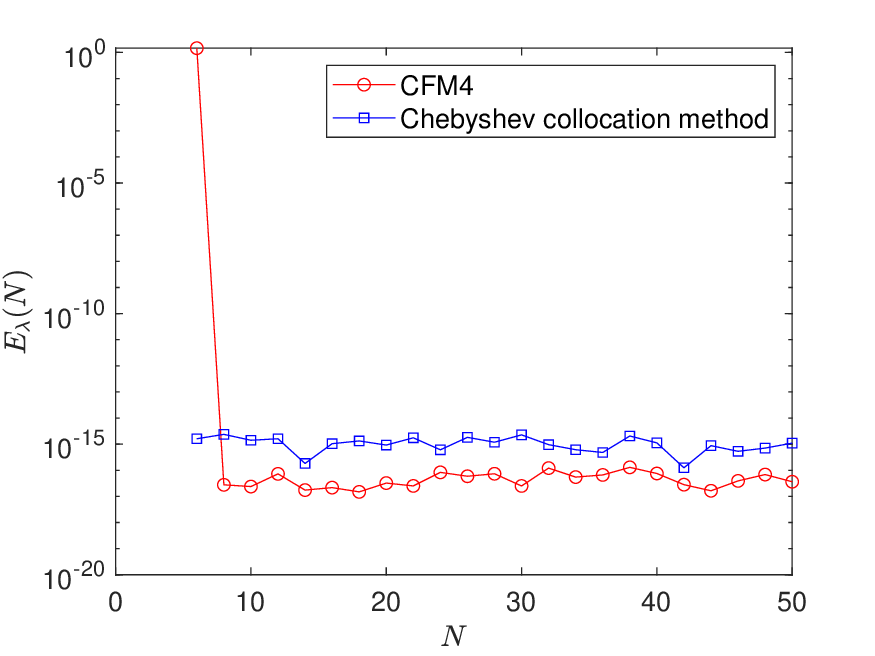}\includegraphics[scale=0.37]{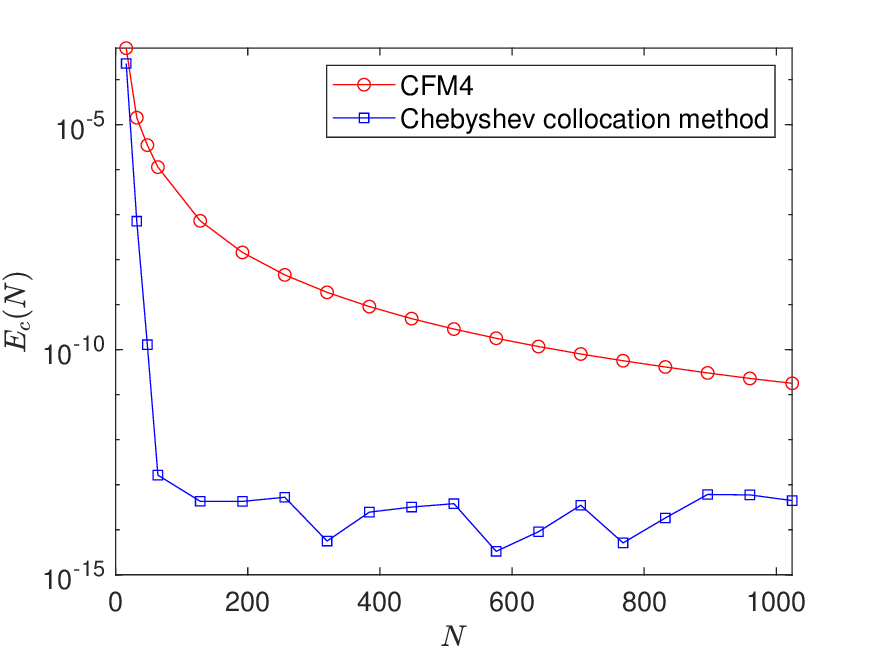}
	\\{\hspace{1cm}\footnotesize(a)\hspace{5cm}(b)\hspace{5cm}(c)}
	\caption{\label{fig1} Error analysis under different mesh grid number $N$ for the dark soliton data~\eqref{darksoliton}. (a) the reflection coefficient $r(\lambda)$; (b)  the discrete spectra $\lambda_1$; (c) the norming coefficient $c_1$.}
\end{figure}

    The continuous spectrum is
	\begin{equation}
			\Sigma=(-\infty,-\tfrac{k}{2}-A_-]
			\cup[-\tfrac{k}{2}+A_+,+\infty),
		\label{eq:darkcontinuum}
	\end{equation}
	with two branch points. 
    The dark-soliton potential is reflectionless, i.e.,
	the reflection coefficient	$r(\lambda)\equiv0 $.
	It is not difficult to show that the exact discrete spectrum and its norming coefficient
	of solution~\eqref{darksoliton} are
	\begin{equation}
		\lambda_1=\frac{k}{2}-v,\ \ 
		c_1(t)=\frac{2a^2}{(v-k-i a)}e^{2a(vt+x_0)},
	\end{equation}
respectively.	
Here, we choose the parameters $t=0, a = 1, k = 1, v = 0.6, x_0 = 0.4, \theta_0 =0$, so that 
$\lambda_{exact}=-0.1$ and $c_{exact}=(-20+50i)\frac{e^{0.8}}{29}$. 
Numerically, we  take $L=20$ so that the domain truncation error can be negligible.
Figure~\ref{fig1} shows  the computation errors of the reflection coefficient, the discrete spectrum and the norming coefficient under different mesh grid number $N$. We can see that the CFM4 method is fourth-order accurate about $N$, while the Chebyshev spectral collocation
method is spectrally accurate.  Interestingly, for the discrete spectrum $\lambda_1$, both methods can achieve machine precision when $N$ is very small. At the exact eigenvalue $\lambda_1$, the gauged
coefficient matrix satisfies
\[
\tilde{X}(x,\lambda_1,t=0)\begin{pmatrix}
	1\\
-e^{-i\theta_0}
\end{pmatrix}=-a\tanh\bigl(a(x-x_0)\bigr)\begin{pmatrix}
1\\
-e^{-i\theta_0}
\end{pmatrix}.
\]
Consequently, the two decaying Jost columns $\tilde{\psi}_{-,1}$ and 
$\tilde{\psi}_{+,2}$ are proportional to
$\operatorname{sech}(a(x-x_0))\begin{pmatrix}
	1\\
	-e^{-i\theta_0}
\end{pmatrix}$, and their Wronskian vanishes. This common 
invariant direction is preserved by both CFM4 
and Chebyshev collocation methods.
Hence, at $\lambda_1$ the two numerically propagated Jost columns
remain parallel, even if their values are not accurately resolved.
The spectral scan supplies initial guesses near this structurally
preserved zero, which is then located by the local root search.
This explains the exceptional accuracy of the targeted eigenvalue
at small spatial resolution $N$, provided that the scan detects it. However, 
this does not imply comparable accuracy for the reflection coefficient $r^{N}(\lambda)$ or the norming coefficient $c^{N}_1$.\\

\textbf{2. Box-shaped initial data of the focusing NLS equation}
 
The box-shaped initial data is an important initial condition in the study of soliton propagation in nonlinear optical fibers~\cite{Mullyadzhanov2021}, which is defined as 
		\begin{equation}
		q_b(x,0)=
		\begin{cases}
			\tilde{A}, & -L_0/2\leq x\leq L_0/2,\\[4pt]
			0, & otherwise,
		\end{cases}
		\label{eqbox}
	\end{equation}
where both $\tilde{A}$ and $L_0$ are real constants, and the exact scattering data $a(\lambda)$ and $b(\lambda)$ are
$$
\begin{aligned}
&a(\lambda) = e^{i\lambda L_0} \left[ \cos(\chi L_0) - i\lambda \sin(\chi L_0) \chi^{-1} \right],\\
&b(\lambda) = -\tilde{A} \sin(\chi L_0) \chi^{-1},
\end{aligned}
$$
with $\chi = \sqrt{\tilde{A}^2+\lambda^2}$, and
the discrete spectra $\lambda_j$ satisfy 
\begin{equation}
\tan(\sqrt{\tilde{A}^2 +\lambda_j^2} L_0) = \frac{\sqrt{\tilde{A}^2 +\lambda_j^2}}{i \lambda_j},	
\end{equation}
and the norming coefficients are
\begin{equation}
c_j=\frac{b(\lambda_j)}{a'(\lambda_j)}=\frac{-i(\tilde{A}^2 +\lambda_j^2)}{\tilde{A}(1-i\lambda_j L_0)}e^{-iL_0\lambda_j}.
\end{equation}

\begin{figure}
	\centering
	\includegraphics[scale=0.37]{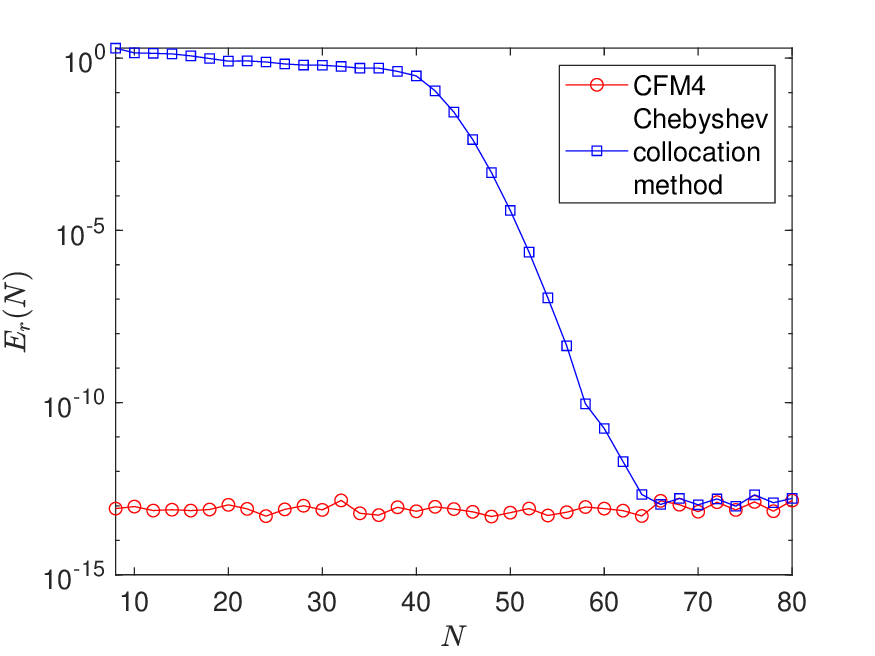}\includegraphics[scale=0.37]{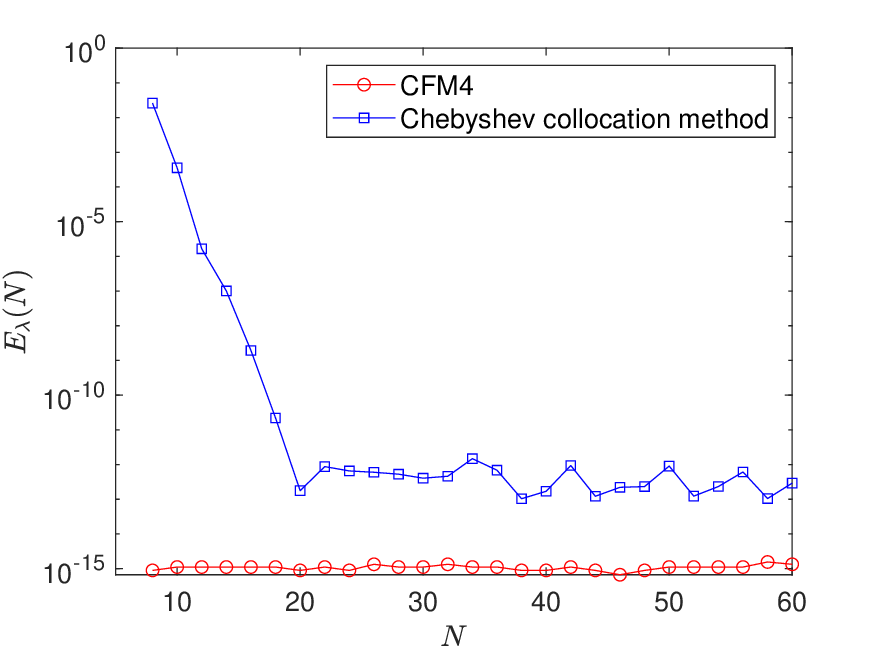}\includegraphics[scale=0.37]{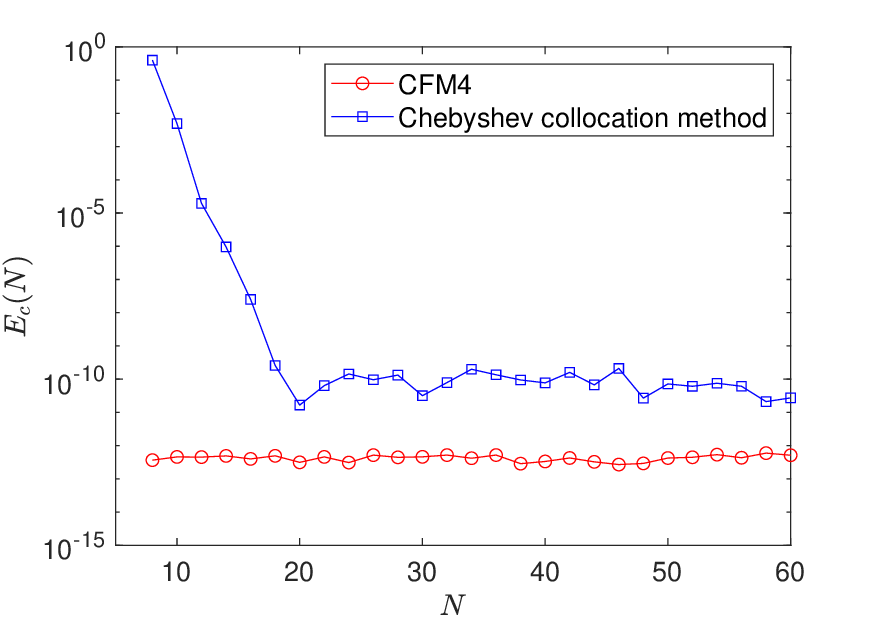}
	\\{\hspace{1cm}\footnotesize(a)\hspace{5cm}(b)\hspace{5cm}(c)}
	\caption{\label{fig2} Error analysis under different mesh grid number $N$ for the box initial data~\eqref{eqbox}. (a) the reflection coefficient $r(\lambda)$; (b)  the discrete spectra $\lambda_j$; (c) the norming coefficient $c_j$,  $j=1,2,...,6$.}
\end{figure}

Here we consider $\tilde{A}=2$ and $L_0=10$, then there exist six discrete spectra on the imaginary axis in the interval $(0, 2i)$.  Numerically, for this compactly supported box potential, the computational interval should be restricted to the support of the potential to avoid discontinuities. We therefore take $L=5$ and the endpoints of the Chebyshev spectral collocation method should be assigned at the support boundaries. 
Figure~\ref{fig2} presents the errors of scattering data for the CFM4 method and Chebyshev spectral collocation method under different mesh grid number $N$. The Chebyshev spectral collocation
method is spectrally accurate, while the CFM4 method can directly achieve machine precision because the potential is constant on each computational interval and the corresponding local propagation is evaluated exactly up to round-off errors. \\ 

	\textbf{3.  Breather data of the focusing NLS equation} 
	
\begin{figure}
	\centering
	\includegraphics[scale=0.37]{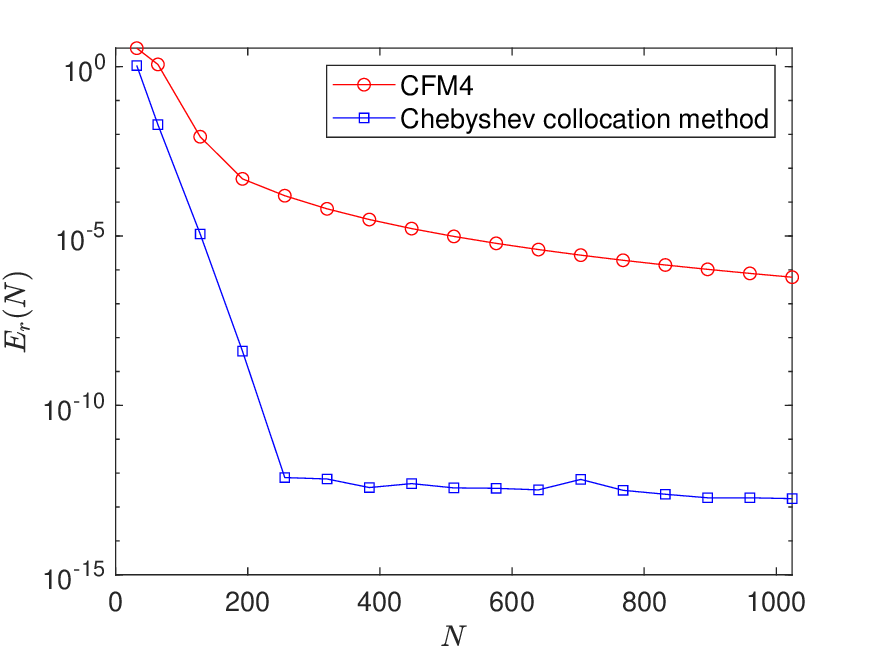}\includegraphics[scale=0.37]{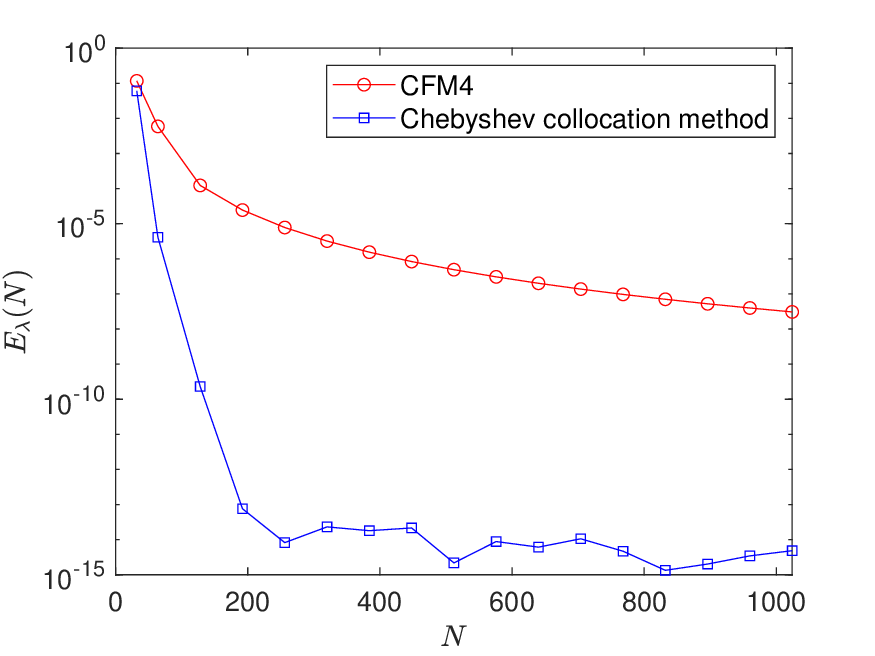}\includegraphics[scale=0.37]{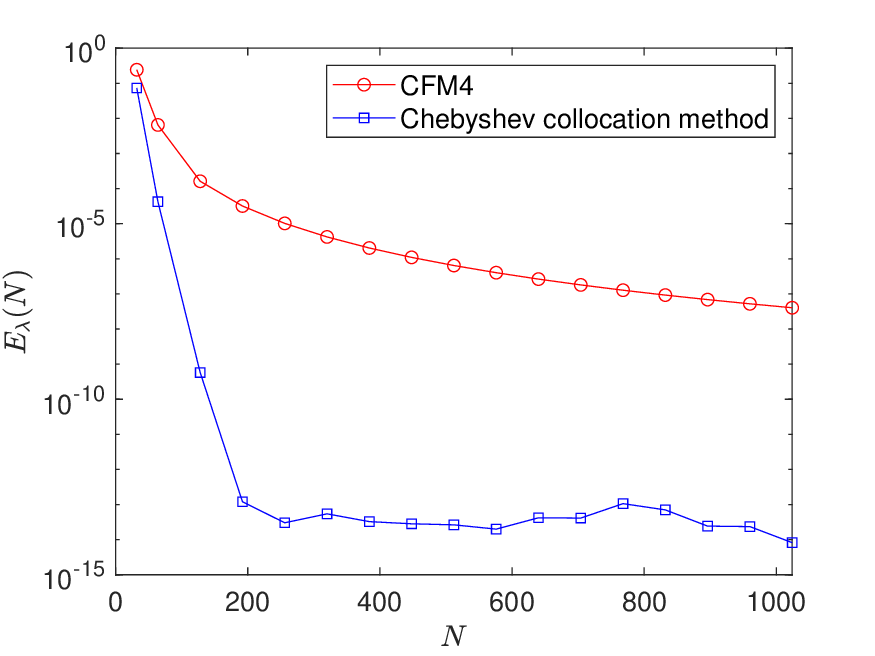}
	\\{\hspace{1cm}\footnotesize(a)\hspace{5cm}(b)\hspace{5cm}(c)}
	\caption{\label{fig3} Error analysis under different mesh grid number $N$ for the breather data~\eqref{breathers}. (a) the reflection coefficient $r(\lambda)$; (b)  the discrete spectra $\lambda_1$; (c) the norming coefficient $c_1$.}
\end{figure}

The analytical one-breather solutions (also called Tajiri-Watanabe breathers) of the focusing NLS equation are~\cite{KiblerChabchoub2015}
\begin{equation}   \label{breathers}
	q_{tw}(x,t) =A_b\left( 1 + 2 \left( R + \frac{1}{R} \right) \cos \alpha \frac{f_1^* f_2}{|f_1|^2 + |f_2|^2} \right) e^{iA_b^2t}, 
\end{equation}		
with
\begin{align*}
	f_1 &= e^{-\phi} - \frac{e^{\phi - i\alpha}}{R}, \quad
	f_2 = e^{\phi} - \frac{e^{-\phi - i\alpha}}{R}, \quad
	\phi = \eta x + \gamma t + \frac{\mu}{2} + i \left( k x + \omega t - \frac{\theta}{2} \right), \\
	\eta &= -\frac{A_b}{2} \left( R - \frac{1}{R} \right) \cos \alpha, \qquad
	k = -\frac{A_b}{2} \left( R + \frac{1}{R} \right) \sin \alpha, \\
	\gamma &= -\frac{A_b^2}{4} \left( R^2 + \frac{1}{R^2} \right) \sin 2\alpha, \qquad
	\omega = \frac{A_b^2}{4} \left( R^2 - \frac{1}{R^2} \right) \cos 2\alpha.
\end{align*}	
where $A_b>0$, the parameters $\alpha$, $R$, $\mu$ and $\theta$ are real, with
$\alpha\in(-\pi/2,\pi/2)$ and $R\geq1$.	 To exclude the Akhmediev case with spatial periodicity, we consider only  $R>1$.
The boundary values for the above breather at any fixed time are
\begin{equation}
	q_{tw}(x,t)\longrightarrow
	\begin{cases}
		-A_b\exp\!\left\{\mathrm{i}
		\left(A_b^2t+2\alpha\right)\right\},
		& x\to-\infty,\\[2mm]
		-A_b\exp\!\left\{\mathrm{i}
		\left(A_b^2t-2\alpha\right)\right\},
		& x\to+\infty.
	\end{cases}
\end{equation}
We can prove that the breather is reflectionless, and the discrete eigenvalue in the upper half-plane and the norming coefficient are respectively
\begin{subequations}
\begin{align}
\lambda_1=&\frac{1}{2}\left(w-\frac{A_b^2}{w}\right), \\
c_1(t)
=&\frac{b_1(t)}{a'(\lambda_1)}
=-2\frac{
	\exp\!\left(\mu+2\gamma t\right)
	\exp\!\left\{
	i(\theta-\alpha-2\omega t)
	\right\}\bigl(w-w^*\bigr)
	\zeta_1 
}{
	R\left(1+\lambda_1/\zeta_1\right)(w+A_b^2/w^*)},
\end{align}
\end{subequations}
with  
\begin{align*}
	w=\mathrm{i}A_bR e^{-\mathrm{i}\alpha},\ \ 
	\zeta_1=\frac{1}{2}\left(w+\frac{A_b^2}{w}\right).
\end{align*}
We choose the parameters $t=0, A_b = 1, R=2, \alpha = 0.2,\mu =1, \theta=0$, so that 
$\lambda_{exact}=0.149001998096296 + 1.225083222301552i$ and $c_{exact}=-0.559916161389928 - 1.154335752039012i$. 
Numerically, we take $L=24$ so that the domain truncation error can be negligible.
Figure~\ref{fig3} shows the computation errors of the reflection coefficient, the discrete spectrum and the norming coefficient under the different resolution $N$. 
We also find  that the CFM4 method exhibits approximately fourth-order convergence, while the Chebyshev spectral collocation method exhibits spectral convergence.  Comparing panels (a) and (c) with the corresponding panels of dark soliton data in Figure~\ref{fig1} , we observe that, for the parameters considered here, the breathers require a larger $N$ to achieve comparable accuracy.  It might be because the breathers have a more intricate spatial dependence of their amplitude and phase compared to the dark solitons.\\

\textbf{4. Step-like initial data of the focusing NLS equation} 

We consider the following initial data for the focusing NLS equation
\begin{equation}
	q_s(x,0)=\begin{cases}
		1,&x<0,\\
		\ii\mathrm{e}^{-\ii x},&0\leq x\leq\pi/2,\\
		2\mathrm{e}^{-3\ii x},&x>\pi/2.
	\end{cases}
	\label{eq:sn-physical-potential}
\end{equation}
Then the left and right backgrounds have parameters
\begin{equation}
	(A_-,B_-,\phi_-)=(1,0,0),
	\qquad
	(A_+,B_+,\phi_+)=(2,3/2,0).
\end{equation}

By direct calculation, on the corresponding physical shore $\delta\in\{+1,-1\}$,
we can obtain the exact scattering matrix for $\lambda\in\SigmaSpec$ as
\begin{equation}
	S^{[\delta]}(\lambda)=ie^{-\frac{\pi}{2}\gamma_+^{[\delta]}\sigma_3}
	\left(V_+^{[\delta]}(\lambda)\right)^{-1}\sigma_3 e^{\frac{\pi}{2}M_0(\lambda)}
	V_-^{[\delta]}(\lambda),
\end{equation}
with
\begin{equation*}
	M_0(\lambda)=i
	\begin{pmatrix}
		-(\lambda-1/2)&1\\
		1&(\lambda-1/2)
	\end{pmatrix}, 
	V_s^{[\delta]}(\lambda)=
	\begin{pmatrix}
		1&1\\[1mm]
		\dfrac{e^{-i\phi_s}}{A_s}
		(\gamma_s^{[\delta]}+i\mu_s)&
		\dfrac{e^{-i\phi_s}}{A_s}
		(-\gamma_s^{[\delta]}+i\mu_s)
	\end{pmatrix}.
\end{equation*}

There is a spectral singularity on the real axis at
\begin{equation}
	\lambda_1 = \frac12.
\end{equation}
satisfying 
\begin{equation}
a^{[\pm1]}(\lambda_1)=S_{11}^{[\pm1]}(\lambda_1)=0,
\qquad
b^{[+1]}(\lambda_1)=\frac{1}{b^{[-1]}(\lambda_1)}=\frac{i}{\varphi}
e^{\mathrm{i}\pi\sqrt5/2}.
\end{equation}
with  $\varphi=\frac{1+\sqrt5}{2}$.
Besides, the corresponding norming coefficients (or the residues) about $\lambda_1$ are
\begin{subequations}
	\begin{align}
	c_1^{[+1]}=\frac{b^{[+1]}(\lambda_1)}{a^{[+1]'}(\lambda_1)}
	&=\frac{5(-3+i\sqrt5)}{14\varphi}
	\exp\left(i\pi\sqrt5\right),\\
    c_1^{[-1]}=\frac{b^{[-1]}(\lambda_1)}{a^{[-1]'}(\lambda_1)}
	&=\frac{5\varphi(3+\mathrm{i}\sqrt5)}{14}
	\exp\left(-\mathrm{i}\pi\sqrt5\right).
	\label{eq:embedded_exact_residue}
	\end{align}
\end{subequations}

\begin{figure}
	\centering
	\includegraphics[scale=0.37]{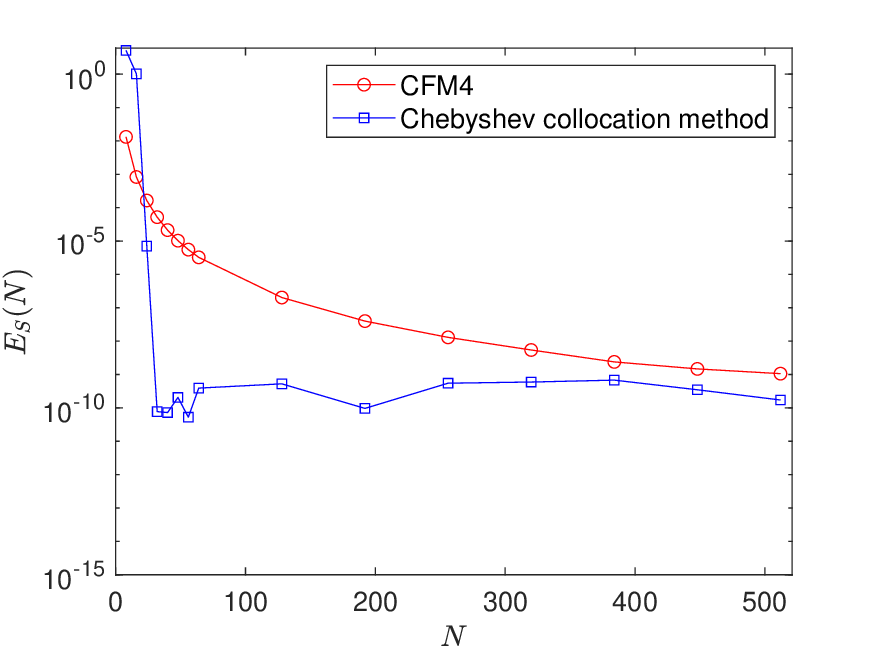}\includegraphics[scale=0.37]{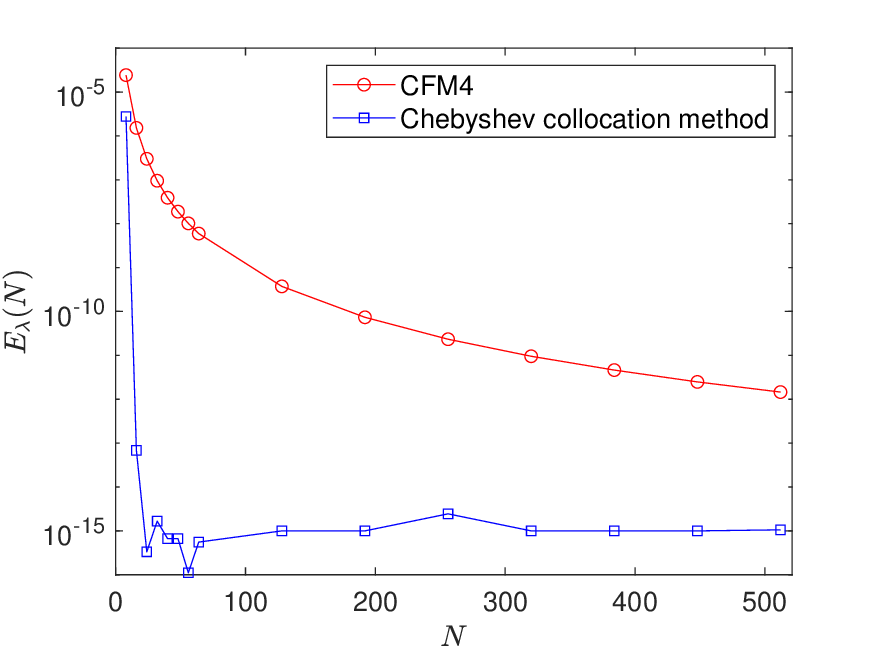}\includegraphics[scale=0.37]{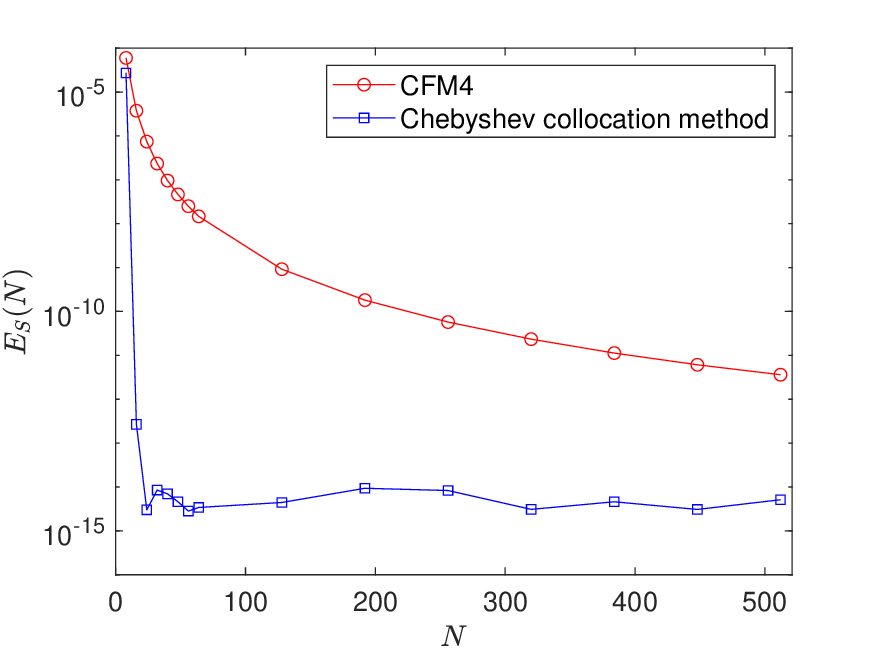}
	\\{\hspace{1cm}\footnotesize(a)\hspace{5cm}(b)\hspace{5cm}(c)}
	\caption{\label{fig4} Error analysis under different mesh grid number $N$ for the step-like initial data~\eqref{eq:sn-physical-potential}. (a) the scattering matrix $S(\lambda)$; (b)  the spectral singularity $\lambda_1$; (c) the norming coefficient $c_1$.}
\end{figure}

Numerically, due to the existence of the spectral singularity, we use the entrywise maximum error of $S(\lambda)$ in the continuous spectrum $\Sigma$ instead of the error of the reflection coefficient $E_{r}(N)$, namely,
\begin{equation}
	E_S(N)=\max_{\delta\in\{+,-\}}
	\max_{\lambda\in\Sigma}
	\max_{p,q\in\{1,2\}}
	\left|\bigl(S_N^{[\delta]}(\lambda)\bigr)_{pq}
	-\bigl(S_{\mathrm{exact}}^{[\delta]}(\lambda)\bigr)_{pq}\right|.
	\label{eq:embedded_full_matrix_error}
\end{equation}
Similar to the box-shaped initial data,  we take $L=\pi/2$,
so that the discontinuities lie at the boundaries of the Jost propagation intervals. This preserves the expected convergence order and reduces the risk of missing spectral singularities due to jumps within a propagation interval. Figure~\ref{fig4} shows the errors of the scattering matrix, the spectral singularity and the corresponding
norming coefficient under different $N$ for the step-like data.  Both numerical methods achieve the corresponding convergence order. However, at the largest values of $N$ considered, the maximum error in $S(\lambda)$ remains of order $10^{-10}$. These errors come from the computation near the branch points:
as $\gamma_+(\lambda)\to0$,  the two columns of the background eigenvector matrix become nearly identical, which amplifies errors when the scattering matrix is recovered from the Jost solutions.

\textbf{Remark 5.1}: Note that, generally, if the potential we consider has interior jump discontinuities, we may divide each Jost propagation interval at the jumps into smooth subintervals so that both numerical methods achieve the expected convergence behavior. The Jost solution remains continuous across a finite jump, so its
terminal value on one subinterval is used as the initial value on the
next, without an additional jump matrix. In the Chebyshev method,
polynomial degree $N$ is used on each subinterval, and the potential
at a shared endpoint is taken as the appropriate one-sided limit.
In the CFM4 method, integration steps are assigned to the
subintervals so that no step crosses a jump.
	
\section{Conclusions and discussions}

In this paper, we have investigated two numerical approaches for computing continuous
and discrete scattering data for the direct scattering transform of the NLS equation with
general step-like oscillatory backgrounds. By removing the background phase
and far-field exponential factors,  both approaches can numerically recover the relevant scattering data efficiently. Scattering matrix and its spectral derivatives are then
computed from the normalized Jost solutions. Employing a Wronskian-based approach, we have also given the accurate discrete-spectrum search method, which can be used to identify
non-embedded eigenvalues and their multiplicities. The search is extended to spectral
singularities by working on the relevant physical shores of the continuous spectrum.

The four examples with known scattering data, i.e.,  dark one-soliton solutions,  box-shaped data, one-breather solutions, and a step-like data with a spectral singularity,
confirm the expected fourth-order convergence of CFM4 and the spectral convergence 
of Chebyshev collocation when the potential is smooth on the propagation interval.
For the potentials with jump discontinuities, we may divide each Jost propagation interval at the jumps into smooth subintervals, or else the numerical methods cannot achieve the desired degree of convergence.  Besides, CFM4 generally produces less accurate scattering data than Chebyshev spectral collocation at small mesh grid number \(N\). As \(N\) increases, however, the computational cost of Chebyshev collocation grows more rapidly.

With suitable adaptations to the corresponding Lax pairs and Jost normalizations, the two methods may also provide a basis for computing scattering data for other integrable models, including multi-coupled nonlinear Schr\"odinger equations~\cite{LiuZhouXieSun2025}, the derivative nonlinear Schrödinger equation~\cite{KaupNewell1978}, and three-wave resonant interaction equations~\cite{KaupReimanBers1979,LiuSunMalomed2023}. Application of the methods to solve the direct scattering problem with general step-like oscillatory boundary conditions can help to study a range of complex nonlinear wave phenomena such as integrable turbulence, soliton gas and the nonlinear stage of modulational instability~\cite{Biondini2016,SotoCrespo2016,SuretEtAl2024}.  Furthermore, the proposed numerical methods can be extended to linear operators with step-like potentials to investigate the associated spectral problems arising in linear stability analysis~\cite{yang2010}.

\vspace{5mm}\noindent\textbf{Acknowledgments}\\

We are grateful to Prof. Qinglin Tang for fruitful discussions and valuable suggestions. This work has been supported by the Fundamental Research Funds for the Central Universities (Grant Nos. 2024CDJXY018 and 2025CDJ-IAIS YB-003).

\end{document}